# Rethinking Frictionless Design: A NeuroIS Investigation of Intentional Friction in Generative AI-Assisted Task Performance

K. Sollazzo*[1], A.J. Karran[1], T. Rolon-Merette[1], C.K. Coursaris[1], S. Sénécal[1], P.M. Léger[1]

[1] HEC Montréal
* corresponding author: katrina.sollazzo@hec.ca

# Abstract

Generative AI assistants increasingly mediate consequential organisational decisions. Interfaces designed to minimise friction may structurally encourage passive acceptance of AI output over deliberate oversight. Drawing on dual-process theory, desirable difficulties research, and predictive processing, this study examined whether intentional friction, that is, deliberately introduced resistance at a decision-relevant point, sustains cognitive engagement with AI-assisted work without imposing unwarranted cost. Participants ($n = 32$) completed a utilitarian enterprise task under a manual control condition and one of three AI modalities: a frictionless chatbot, a synthesis-based chatbot, and a distribution-based chatbot. Perceptual, behavioural, pupillometric, and electroencephalographic data were recorded. AI assistance raised confidence and trust but lengthened completion time. Contrary to a friction-quantity account, the two friction-augmented interfaces did not differ from the frictionless chatbot on perceptual or behavioural measures, yet they diverged at the neurophysiological level, producing contrasting spectral and connectivity signatures. The synthesis-based condition combined the most favourable descriptive profile with elevated frontal theta, consistent with friction organised around a bounded, resolvable discrepancy; the distribution-based condition showed global desynchronization and the highest reported workload, consistent with unresolved, distributed demand. The character of friction may determine whether AI interaction design supports or undermines the engaged oversight that accountable human-AI collaboration requires.

# 1. Introduction

As generative artificial intelligence (AI) systems become embedded in everyday knowledge work, design has largely converged on a single objective: minimise user effort. Interfaces are pared back, steps are collapsed, and assistance is made as fluent as the underlying model allows. This objective inherits a long and largely justified tradition in human-computer interaction (HCI) research, in which removing unnecessary steps, ambiguity, and delay is synonymous with good design (Xu et al., 2023). What that tradition did not anticipate is a class of systems that absorb both the mechanical cost of a task and its judgement. When an AI assistant provides a decision rather than the means to reach it, fluency of interaction ceases to be a virtue and becomes a design flaw. Users become recipients of machine output rather than agents in the task, and task engagement, accountability, and critical scrutiny degrade accordingly, a structural risk that scales with the sophistication and autonomy of the AI tools involved (Cox et al., 2016; Merritt et al., 2019).

One response to this risk is to deliberately reintroduce what decades of design have tried to remove: *intentional friction*. We use the term to denote a design constraint embedded in an interactive system that introduces cognitive resistance at a decision-relevant point in the interaction flow, thereby keeping the user meaningfully engaged in the decision process rather than merely present. Lee and See (2004) identify miscalibration, reliance exceeding what a system’s reliability warrants, as a key failure mode of human-automation interaction, and frictionless design is structurally conducive to it because it removes the junctures at which a user would otherwise weigh machine output against their own judgement. Organisations deploying AI for consequential administrative work, such as expense authorisation, resource procurement, and payroll processing, therefore have a governance interest in substantive, not nominal, oversight. Whether it is depends on a prior and largely unexamined question: whether interfaces differing in the resistance they impose differ in the cognitive processes users bring to them.

Research on friction has largely addressed this question within a single framework. Design friction, positive friction, and microboundaries are treated as adjustable elements, the goal being to find the level that promotes careful consideration without causing users to abandon the task (Chen & Schmidt, 2024; Cox et al., 2016; Mejtoft et al., 2019). This treatment assumes that different friction designs vary only in intensity. Our study departs from that assumption by employing two modalities that create structurally different forms of resistance. One presents the interaction as a single, integrated discrepancy that the user must resolve within their current model of the task; the other disperses the same information across parallel channels, and offers no model scaffold for reconciliation. Predictive processing theories (Clark, 2013; Friston, 2010) hold that these cases are not equivalent. Resolvable, specific discrepancies promote effective model updating, whereas unresolvable, distributed discrepancies impose cost without benefit. The distinction echoes the desirable difficulties concept, in which conditions that hinder immediate ease of understanding can enhance long-term learning and retention (Bjork & Bjork, 2011; Bjork, 1994). We draw on that concept as a guiding principle, as this study measures no delayed outcomes. It posits that ease and quality of information processing are separable: if the two modalities differ in kind rather than degree, they should produce distinct processing signatures even when magnitude measures agree.

Testing this prediction requires a multimethod approach, because instruments differ not only in sensitivity but in the property they index. Behavioural and self-report measures may not fully capture the physiological dynamics of processes that are automatic, unconscious, or difficult to access through introspection (Dimoka et al., 2012; Riedl & Léger, 2016), and neither they nor the physiological indices conventionally paired with them characterise how processing is organised rather than how much of it a task demands. Electroencephalography (EEG) supplies that characterisation. Oscillatory activity and inter-regional coupling reflect the coordination of processing across cortical systems (Riedl, 2022). Magnitude measures assess whether the interaction modalities differ in load, whereas spectral measures assess whether they differ in structure. EEG, therefore, serves two functions here. It establishes whether intentional friction alters information processing relative to a frictionless baseline, and whether two friction designs alter it in the same way.

We therefore employed a multimethod NeuroIS framework to investigate intentional friction in generative AI-assisted work. Using a generative artificial intelligence assistant (GENAIA) implemented on a prototype corporate intranet, we evaluated three modes of AI interaction against a manual control condition: a frictionless chatbot, a chatbot enhanced with a synthesising summary panel, and a dual-pane chatbot integrated with a task form. Perceptual outcomes were recorded via questionnaire, cognitive dynamics via pupillometry, and neural activity by EEG spectral and connectivity analyses. Assistant reliability was held constant at ceiling: the GENAIA produced no erroneous content or decisions in any condition. As calibration is a relationship between reliance and variation in reliability, our design speaks to the nature of engagement-friction prompts rather than to the accuracy of the trust accompanying it. We formulated the following research question to motivate this study:

> ***RQ**: To what extent, and in what manner, does the character of AI interaction friction influence users' cognitive dynamics, task performance, and perceptions of a generative AI assistant?*

These clauses frame an investigation that is at once substantive, concerning the effects of friction on human-AI interaction outcomes, and methodological, concerning the value of NeuroIS approaches for capturing cognitive phenomena that traditional measures miss. The work contributes to the literature on human-centred AI (HCAI) design, to the emerging governance discourse around human oversight of AI in organisational settings, and to the methodological repertoire of information systems research.

# 2. Theoretical Background

## 2.1 Human-AI Collaboration and the Frictionless Paradigm

Human-computer interaction has historically treated the reduction of user effort as a primary design value. From command-line interfaces through graphical interfaces to natural language dialogue, each generation of interface design has lowered the threshold between user intention and system action (Baecker, 2008; Myers, 1998). Artificial intelligence, defined as software and hardware systems designed to achieve complex goals by perceiving their environment, interpreting data, reasoning, and acting (Samoili et al., 2020), has accelerated this trajectory through conversational agents that collapse the interface into dialogue (Xu et al., 2023). Multipurpose AI assistants capable of multi-round dialogue, novel output generation, and agentic task execution now perform substantial enterprise work, automating administrative processes and directing users through complex multi-step tasks (Adamopoulou & Moussiades, 2020; Dwivedi et al., 2023; Gkinko & Elbanna, 2022; Mazingue, 2023).

HCAI has emerged as a design philosophy oriented toward ensuring that AI systems enhance, rather than replace human capabilities, treating ethical alignment, reliability, and human control as design criteria (Shneiderman, 2022). Its unresolved tension, and the motivating tension of this study, is that the interface property HCAI inherits from its parent discipline works against the property it seeks to protect. Effort minimisation, or frictionless interaction, is a well-established indicator of interaction quality, whereas meaningful human participation requires that the user retain a cognitive contribution the interface is otherwise engineered to eliminate. How interface design choices modulate this trade-off has received limited empirical attention, and it is the question this study addresses.

## 2.2 Intentional Friction: Definition, Mechanism, and Governance Function

The construct of intentional friction entered the HCI and HCAI literatures under several labels, including design friction (Mejtoft et al., 2019), positive friction (Chen & Schmidt, 2024), and microboundaries (Cox et al., 2016), but the construct itself remains underspecified. We define intentional friction as a deliberate design constraint embedded within a system that introduces controlled cognitive resistance at a decision-relevant point in the interaction flow, with the normative purpose of sustaining user engagement in the decision process, preserving meaningful agency, and cultivating critical oversight of system outputs. These are the aims the construct is designed to serve, rather than the guaranteed effects of any single implementation; the present study investigates the first directly.

Three qualifications separate intentional friction from adjacent phenomena. Deliberateness distinguishes it from accidental friction, where usability failures, suboptimal information architecture, and interface defects impose incidental rather than purposive resistance (Mejtoft et al., 2019). The controlled character of the resistance distinguishes it from arbitrary difficulty that imposes cognitive overload; intentional friction is calibrated to engage deliberate processing without inducing avoidance, frustration, or task abandonment, implemented as the minimum intervention sufficient to shift the user’s cognitive state (Cox et al., 2016). Decision-relevant placement distinguishes it from impedance applied indiscriminately across the interaction flow; it is sited where unreflective AI compliance would otherwise occur, at the moment of consequential choice (Chong et al., 2021). Together these mark the construct's conceptual perimeter, separating intentional friction from poor UX (unintentional resistance), cognitive overload (uncontrolled resistance), and speed bumps (resistance without decision relevance).

Kahneman’s (2011) dual-process framework offers a parsimonious perspective on the systematic risk frictionless AI poses. System 1 is fast, automatic, associative, and effortless, well-adapted to pattern recognition and to decisions where speed matters more than deliberation. System 2 is slow, deliberate, rule-governed, and effortful, engaged when tasks require sustained reasoning, evidence evaluation, or accountability for outcomes. They produce cognitive products that differ in reliability, susceptibility to bias, and the conditions under which errors arise. By removing the need for user judgement at each step, friction-free AI systematically recruits System 1: users receive AI outputs and act on them without deliberation, because nothing in the design gives them reason to deliberate. This efficiency is obtained by offloading cognitive work from the user to the AI. Where the system is reliable, the trade is beneficial. Where it is uncertain, systematically biased, or wrong in ways the user cannot detect, it becomes a structural liability (Merritt et al., 2019; Parasuraman & Manzey, 2010). Intentional friction intervenes not by adding arbitrary effort but by reinstating the conditions for System 2 processing at the decision points where deliberate cognition is most consequential.

The intervention rests on a premise with established precedent in the desirable difficulties literature developed by Bjork and colleagues (Bjork & Bjork, 2011; Bjork, 1994). A desirable difficulty reduces the fluency of immediate cognitive performance while improving the depth, durability, and transferability of the resulting representation. Ease and quality of processing are therefore separable: conditions that make cognition harder in the moment can force the system to build generative, actively elaborated representations rather than passively receive surface information. Applied to AI interaction, structured resistance inserted at decision-relevant junctures may stop users from accepting AI outputs by default, and instead require them to evaluate and integrate those outputs. We adopt this literature as a design principle rather than a testable mechanism, since desirability in that tradition is adjudicated by delayed outcomes such as retention and transfer, which this study does not collect. The construct nonetheless supplies the dissociability premise itself, where a design variable defined solely by the effort it adds cannot distinguish productive from unproductive difficulty.

A third framework, predictive processing, explains why that distinction should arise and generates this study's central prediction. Predictive processing holds that the brain continuously generates hierarchical predictions about incoming information and revises its internal models in response to precision-weighted mismatches between anticipated and received input (Bubic et al., 2010; Clark, 2013). Within this framework, the quality of cognitive processing depends on the character of those discrepancies rather than the volume of information received. Discrepancies that are specific, bounded, and resolvable drive productive mental model updating and deeper representational elaboration; discrepancies that are diffuse or structurally unresolvable impose greater cost without corresponding benefit (Bubic et al., 2010; Clark, 2013).

This distinction maps directly onto the two friction designs examined here, which were specified in advance to instantiate structurally different forms of resistance rather than successive quantities of the same one. The synthesis-based modality (Mi2) operationalises friction through structured reformulation: it presents a synthesised restatement of the interaction content, introducing a discrepancy the user must actively resolve against their prior task representation. That discrepancy is productive because it is organised around a coherent scaffold rather than left unstructured. The distribution-based modality (Mi3) operationalises friction through attentional distribution: the dual-pane interface confronts the user with two simultaneous information streams to be managed in parallel (Pouw et al., 2019) without an integrative scaffold for resolution. The two modalities are therefore not different degrees of the same friction. They instantiate structurally distinct forms of resistance whose consequences should be distinguishable in the organisation of cognitive processing, even when magnitude measures return equivalent values.

Beyond its cognitive function, intentional friction serves a governance function within the sociotechnical system of human-AI work arrangements. Lee and See (2004) identify miscalibration, trust exceeding a system’s actual reliability, as the critical failure mode in human-automation interaction. Frictionless design is structurally conducive to that failure because it removes the checkpoints at which users would otherwise assess AI output against their own judgement. Friction sited at those checkpoints has accordingly been proposed as a means of reopening evaluation and holding trust in active calibration with system reliability. This motivates the present investigation but is not among its claims: calibration is a relation between reliance and variation in reliability, and reliability was held constant in this design. We posit that interfaces differing in the resistance they impose also differ in the cognitive processes users bring to them, a necessary condition for any subsequent claim about trust calibration. The governance stake remains material in organisational contexts such as the enterprise tasks employed here, where errors carry genuine risk.

## 2.3 Perceptual Responses to AI Interaction

Users' perceptual responses to AI systems are a well-studied dimension of HCAI research. The Technology Acceptance Model (Davis, 1989; Marangunić & Granić, 2015) provides the foundational framework, positioning perceived usefulness as the primary antecedent of technology acceptance. Several related constructs address adjacent facets of a user’s appraisal process. Confidence in the system refers to users’ assessment of how reliably the system produces correct and helpful suggestions (Falconnet et al., 2023; Karran et al., 2022). Trust is the attitude that a system will help achieve an individual's goals in a situation characterised by the level of uncertainty and vulnerability (Lee & See, 2004). Sense of agency, the lived experience of controlling events through one’s own behaviour (Wen et al., 2015), has received increasing attention as an indicator of substantive human involvement in decision-making mediated by artificial intelligence.

The two accounts of friction yield divergent predictions about how these appraisals vary across the modalities examined here, and the hypotheses below are organised to resolve that divergence. On the intensity account prevalent in the friction literature, friction designs differ in the amount of resistance imposed, so the frictionless chatbot should differ from the friction-augmented modalities taken together. On the structural account developed in Section 2.2, the two friction-augmented modalities embody different forms of resistance, so aggregating them conceals rather than explains their effects. Each construct is therefore addressed across three tiers of hypotheses. Tier (a) compares AI-assisted performance with manual completion and is common to both accounts. Tier (b) contrasts the pooled friction-augmented modalities with the frictionless chatbot, following the intensity account. Tier (c) compares the synthesis-based modality (Mi2) with the distribution-based modality (Mi3), following the structural account. Because the structural account predicts that synthesis produces resolvable discrepancies whereas distribution generates unresolvable demands, the tier (c) predictions for the appraisal constructs share a single derivation rather than requiring separate justification for each.

Perceived usefulness is determined by output quality, relevance, and the degree to which the system reduces task effort; richer information provision has been associated with higher user satisfaction (Cheng & Jiang, 2020; Kuhail et al., 2022). AI systems that automate routine steps or provide decision-relevant information should be perceived as more useful than manual alternatives (Cheng & Jiang, 2020). Both friction modalities provide additional information relative to the frictionless chatbot, which, consistent with research on decision support systems (Gönül et al., 2006), should further enhance perceived usefulness.

**H1a:** Users will perceive an AI-assisted information system as more useful than a non-AI-assisted system when performing utilitarian tasks. **H1b:** Friction-augmented AI modalities (Mi2 and Mi3) will be perceived as more useful than a frictionless chatbot. **H1c:** The synthesis-based modality will be perceived as more useful than the distribution-based modality.

Confidence depends on perceived performance consistency and on the richness of the information the system provides. Studies of decision support systems show that richer explanations and greater information provision increase users' reliance on and acceptance of AI recommendations (Gönül et al., 2006; Wanner, 2020). Friction designs that expose more of the AI's output structure should therefore raise users' confidence by reducing the opacity of the system's recommendations (Chong et al., 2022; Wanner, 2020).

**H2a:** Users will report higher confidence in an AI-assisted system than in a non-AI-assisted system when performing utilitarian tasks. **H2b:** Friction-augmented AI modalities will engender higher confidence than a frictionless chatbot. **H2c:** The synthesis-based modality will engender higher confidence than the distribution-based modality.

Trust is similarly sensitive to system transparency, interface predictability, and the availability of supporting information (Casadei et al., 2022; Hudon et al., 2021). Friction designs that surface more information about task status and require more deliberate engagement should align with users' need for systemic legibility.

**H3a:** Users will report higher trust in an AI-assisted system than in a non-AI-assisted system when performing utilitarian tasks. **H3b:** Friction-augmented AI modalities will produce higher user trust than a frictionless chatbot. **H3c:** The synthesis-based modality will produce higher trust than the distribution-based modality.

Frictionless AI designs have been argued to erode the sense of agency by removing the user from consequential choice points (Friedland, 2020; Pagliari et al., 2022), whereas friction elements that require additional user input should restore it by creating moments of deliberate, accountable choice (Chong et al., 2021).

**H4a:** Users will report a higher sense of agency in a manual control condition than in AI-assisted conditions. **H4b:** Friction-augmented AI modalities will produce a higher sense of agency than a frictionless chatbot. **H4c:** The synthesis-based modality will produce a higher sense of agency than the distribution-based modality.

AI delegation and assistance have been linked to improved task efficiency in collaborative settings (Hemmer et al., 2023; Peng et al., 2023). Friction modalities, which introduce additional steps and information structures, should partially offset that advantage. The tier (c) prediction for task performance reverses the direction of the preceding hypotheses: on the structural account, parallel management without an integrative scaffold imposes a coordination cost that does not culminate in a completed representation. Distribution-based friction should therefore be slower than synthesis-based friction and thus will be appraised less favourably. This asymmetry separates the structural account from a simple hierarchy in which one modality is superior across all dimensions.

**H5a:** Users will complete utilitarian tasks faster with AI assistance than without. **H5b:** Friction-augmented AI modalities will require longer task completion times than a frictionless chatbot. **H5c:** The distribution-based modality will require longer completion times than the synthesis-based modality.

## 2.4 Cognitive Load, Automation, and the NeuroIS Contribution

Automation bias, the tendency to over-rely on automated recommendations at the expense of independent judgement, has been documented across healthcare, transportation, and financial contexts (Lyell et al., 2018; Parasuraman & Manzey, 2010). Its underlying mechanism is a reduction in active cognitive engagement: as AI absorbs more of the processing work, users withdraw from System 2 deliberation and become more vulnerable to error when the system is wrong (Kahneman, 2011; Pattyn et al., 2008). Research on maintaining the human in the loop (Wu et al., 2022) reflects this concern directly, and cognitive load measurement is central to monitoring whether that loop remains meaningfully closed. The cognitive load literature consistently finds that automation reduces processing demands on the user (Brachten et al., 2020; De Bruyne et al., 2023), and friction is expected to reverse that reduction in part by reinstating System 2 processing and raising information-integration demands (Kahneman, 2011; Pouw et al., 2019).

Cognitive load can be measured in several ways, and studies commonly distinguish perceived and experienced cognitive load. Perceived cognitive load is assessed through self-report instruments (i.e., NASA-TLX)(Hart & Staveland, 1988). Experienced cognitive load is assessed physiologically, and pupillometry is among the best validated indices: task-evoked pupillary responses correlate with processing demands and have been applied extensively in laboratory and applied HCI research (Beatty, 1982; Krejtz et al., 2018). The relationship between pupil diameter and task load is non-linear. A substantial body of pupillometry research documents an inverted U-shaped function in which the pupil dilates with increasing task load up to the individual's processing capacity, beyond which additional demand is associated with constriction rather than continued dilation (Granholm et al., 1996; Kosachenko et al., 2023; Poock, 1973). This characterisation is theoretically distinct from one in which pupil size increases with load and then plateaus at capacity without reversing (Cabestrero et al., 2009; Peavler, 1974). An inverted-U implies that cognitive and physiological effort are actively withdrawn once demands exceed available resources, whereas a plateau implies that effort is sustained even under overload (Kosachenko et al., 2023). Comparable non-monotonicity has been reported for frontal theta measured by EEG, indicating that physiological indices of cognitive load do not increase uniformly with task demand (Kosachenko et al., 2023).

Self-reported load is generally taken to increase monotonically with demand, whereas pupil dilation may exhibit a downward curve under sufficiently high demand. The two are therefore not interchangeable operationalisations of a single construct, and we treat them as separate dependent constructs, each with its own hypotheses. Divergence between them serves as a diagnostic, indicating whether users have disengaged cognitively rather than simply experienced greater effort. Both share a limitation: each yields a global, temporally coarse estimate of the magnitude of processing demand without characterising its structure.

**H6a:** The mode of AI interaction will significantly influence perceived cognitive load, as reflected in self-reported workload. **H6b:** Friction-augmented AI modalities will produce higher perceived cognitive load than a frictionless chatbot. **H6c:** Perceived cognitive load will be higher under the distribution-based modality than under the synthesis-based modality.

**H7a:** Experienced cognitive load, indexed by the task-evoked pupillary response, will be lower under AI assistance than under manual completion. **H7b:** Experienced cognitive load will be greater under friction-augmented modalities than under a frictionless chatbot. **H7c:** The task-evoked pupillary response will be smaller under the distribution-based modality than under the synthesis-based modality, diverging from perceived load.

Neurophysiological measurement addresses the limitation both cognitive load indices share. Within the NeuroIS framework (Dimoka et al., 2012; Riedl & Léger, 2016), EEG has been used to investigate attention, memory, decision-making, and cognitive load in IS contexts. Time-frequency decomposition of the EEG signal yields power estimates across frequency bands with distinct functional associates: theta (4-8 Hz) indexes working memory and executive function; alpha (8-12 Hz) reflects cortical inhibition and attentional modulation; beta (15-30 Hz) is associated with active engagement and task processing (Klimesch, 1999). The bands are not independent channels but components of a spectral profile whose relative composition characterises how processing is organised rather than how much of it a task demands.

This property generates predictions that the cognitive load measures cannot provide. If the synthesis-based modality (Mi2) manifests resolvable prediction error, it should yield spectral signatures of integrative model updating, indicating prediction error encoding and working memory consolidation (Bubic et al., 2010; Friston, 2010): coordinated theta and alpha consistent with active synthesis and integration of AI output. If the distribution-based modality (Mi3) involves diffuse, unresolved prediction error, it should instead generate activity reflecting attentional management under distributed demand, a fragmented profile lacking the low-frequency coordination associated with effective model updating. Both modalities may generate similar subjective ratings and pupillary responses while differing in this respect; spectral measures test that possibility rather than assume it.

**H8a**: AI-assisted task performance will produce spectral signatures distinct from manual task performance. **H8b**: Friction-augmented modalities will differ from the frictionless chatbot in spectral power, with elevated frontal theta and increased alpha reflecting the additional integrative demand that friction imposes. **H8c**: The two friction-augmented modalities will differ from one another in the organisation of oscillatory activity rather than in its overall magnitude.

In this final third-tier hypothesis, the synthesis-based modality is expected to produce coordinated theta and alpha activity consistent with integrative model updating, whereas the distribution-based modality is expected to produce a fragmented profile lacking low-frequency coordination. The coordination construct on which H8c rests concerns relationships among cortical regions rather than activity within them and is therefore examined further through functional connectivity analysis. Absent an established basis for predicting specific edges or networks under either friction design, the connectivity analysis is exploratory throughout and is reported separately from the hypothesis tests.

Figure 1 illustrates the resulting research model. Interaction modality is the independent variable at four levels, associated with three categories of dependent measures: perceptual and behavioural outcomes (H1 to H5), cognitive load assessed both subjectively and physiologically (H6 and H7), and neurophysiological engagement quantified spectrally (H8). Each category is analysed across the three contrast tiers: AI assistance against manual completion, friction against frictionless AI interaction, and the two friction designs against each other.

**Figure 1.**

*Research Model*

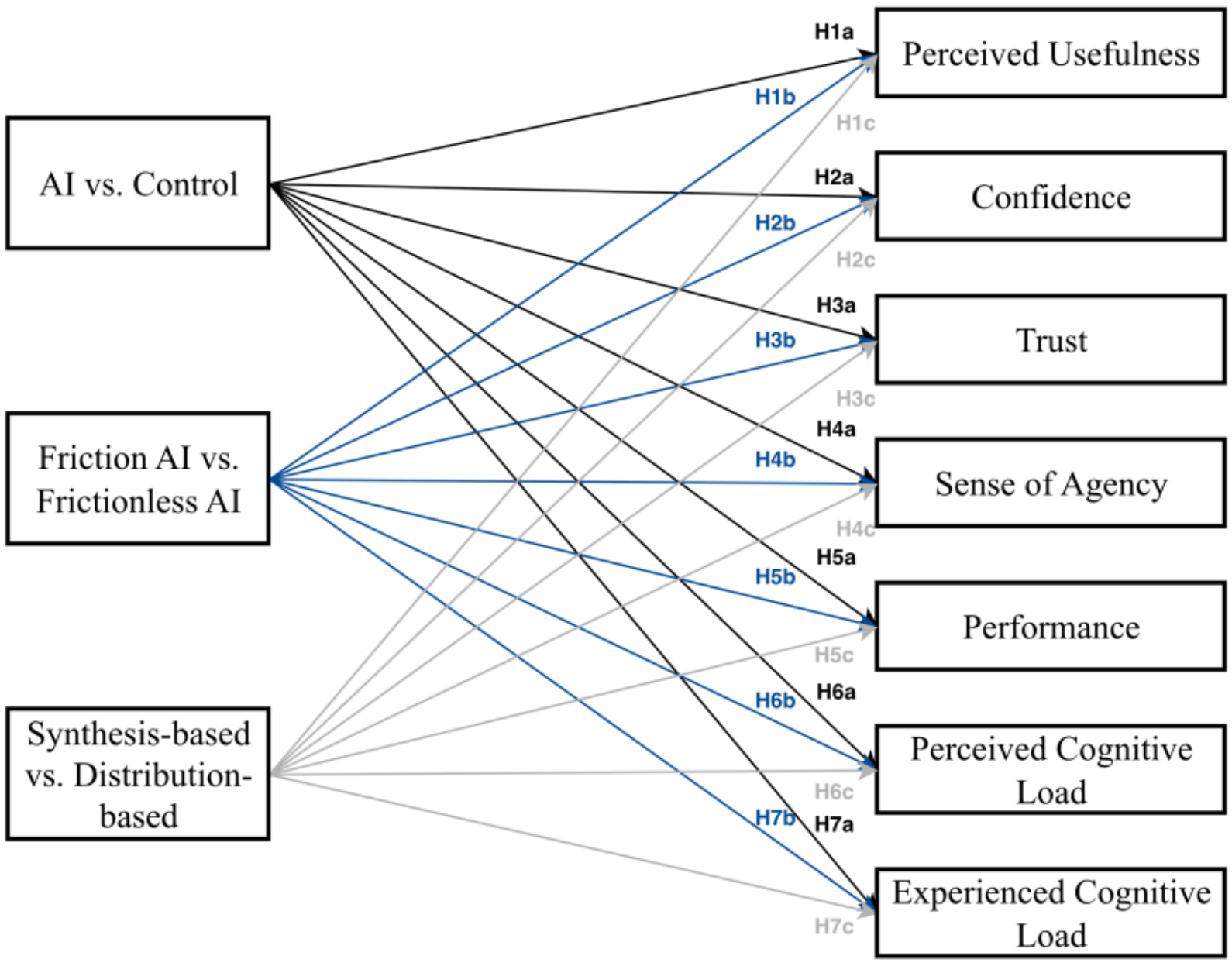

*Note.* Research model depicting hypothesised relationships among interaction modality, perceptual outcomes, task performance, and cognitive load.

Given the limited empirical research on intentional friction in generative AI systems, this study prioritised internal validity. Complex or open-ended tasks would introduce extraneous variance from user domain expertise, individual problem-solving strategies, and extended temporal dynamics, any of which could obscure measurement of the relationships specified above. The study therefore applied simple intentional friction to a standardised administrative task under controlled experimental conditions. This design supports attributing observed variance in perceptual, pupillometric, and neurophysiological outcomes to the friction manipulations themselves, at the cost of restricting generalisability to routine tasks of comparable structure. The hypothesis tests specified above are confirmatory; the connectivity analysis and the sample size available for the neurophysiological measures place the corresponding results closer to the exploratory end, and they are interpreted accordingly.

# 3. Methodology

## 3.1 Experimental Design

The study employed a mixed factorial design. AI interaction modality was manipulated between subjects at three levels: a frictionless chatbot (Mi1), a chatbot augmented with a synthesising panel (Mi2), and a dual-pane chatbot integrated with a task form (Mi3). Each participant also completed a manual control condition (MiC) without AI assistance, yielding a within-subjects comparison between AI-assisted and unassisted task performance. Condition order was counterbalanced, and participant assignment to task scenarios was randomised.

This design supports the three contrast tiers specified in Section 2. The within-subjects factor addresses tier (a), comparing AI assistance with manual control. The between-subjects factor addresses tiers (b) and (c), comparing friction-augmented modalities with the frictionless chatbot and the two friction-augmented designs with one another.

## 3.2 Participants

Thirty-six participants were recruited from a Canadian business school participant panel. Data quality was assessed using responses to an attention check. Accordingly, four participants were excluded, resulting in a sample of $n = 32$ (age $M = 28.6$, $SD = 6.43$; 16 female; see section 3.6.1). Eligibility criteria included English proficiency and familiarity with business organisational processes. The study received approval from HEC Montréal’s Research Ethics Board (Ethics Certificate #2023-5385), and all participants provided free and informed consent.

## 3.3 Stimuli and Interaction Modalities

Participants completed standardised administrative tasks on a prototype corporate intranet developed in collaboration with an industrial partner. Tasks comprised expense authorisation, resource procurement, and payroll requests, selected for their routine structure and their resemblance to consequential enterprise workflows. AI conditions were served by the same GENAIA, built on a pre-trained large language model (LLM-Gpt3x) fine-tuned for enterprise utilitarian tasks and operating in real time. GENAIA reliability was held constant across all conditions: the assistant produced no erroneous content or decisions in any trial, and no errors were introduced by design.

The three AI interaction modalities were specified in advance to instantiate structurally different forms of friction rather than monotonic increases of the same type, consistent with the theoretical development and the tier (c) hypotheses:

**Mi1, frictionless chatbot:** A standard single pane text-based conversational interface in which the AI responds directly to user queries. The assistant prompted for task parameters via dialogue and executed the request upon receiving user confirmation. No representation of the task state was presented outside of the conversational interface. This modality represents the baseline frictionless design against which the two friction-augmented modalities are compared.

**Mi2, synthesis-based friction:** The conversational interface was augmented with a summary panel presenting a structured restatement of the interaction content prior to submission. The panel reformulates dialogue into a single organised representation, requiring the user to reconcile it with their prior task representation before proceeding. It is displayed above the conversation window, synthesising the key outputs of the interaction as they unfold.

**Mi3, distribution-based friction:** A dual-pane interface displayed the conversational thread alongside a structured task requiring direct action to complete. Information was distributed across two concurrent streams requiring parallel management (Pouw et al., 2019) without an integrative representation from which reconciliation could occur.

**MiC, manual control:** Participants completed equivalent tasks by manually navigating the intranet to locate and complete the relevant forms, performing the full task without AI assistance.

## 3.4 Procedure

Participants arrived at the laboratory, provided signed consent, and were fitted with measurement equipment. A 90-second eyes-open fixation baseline was recorded to establish individual physiological reference points for both pupillometry and EEG. Participants then completed a series of tasks distributed across control and AI-assisted conditions, using one modality throughout. A pre-study questionnaire collected demographic data, and a post-condition psychometric battery was administered immediately after each task to assess perceptual outcomes.

**Figure 2.**

*Stimuli by Modality*

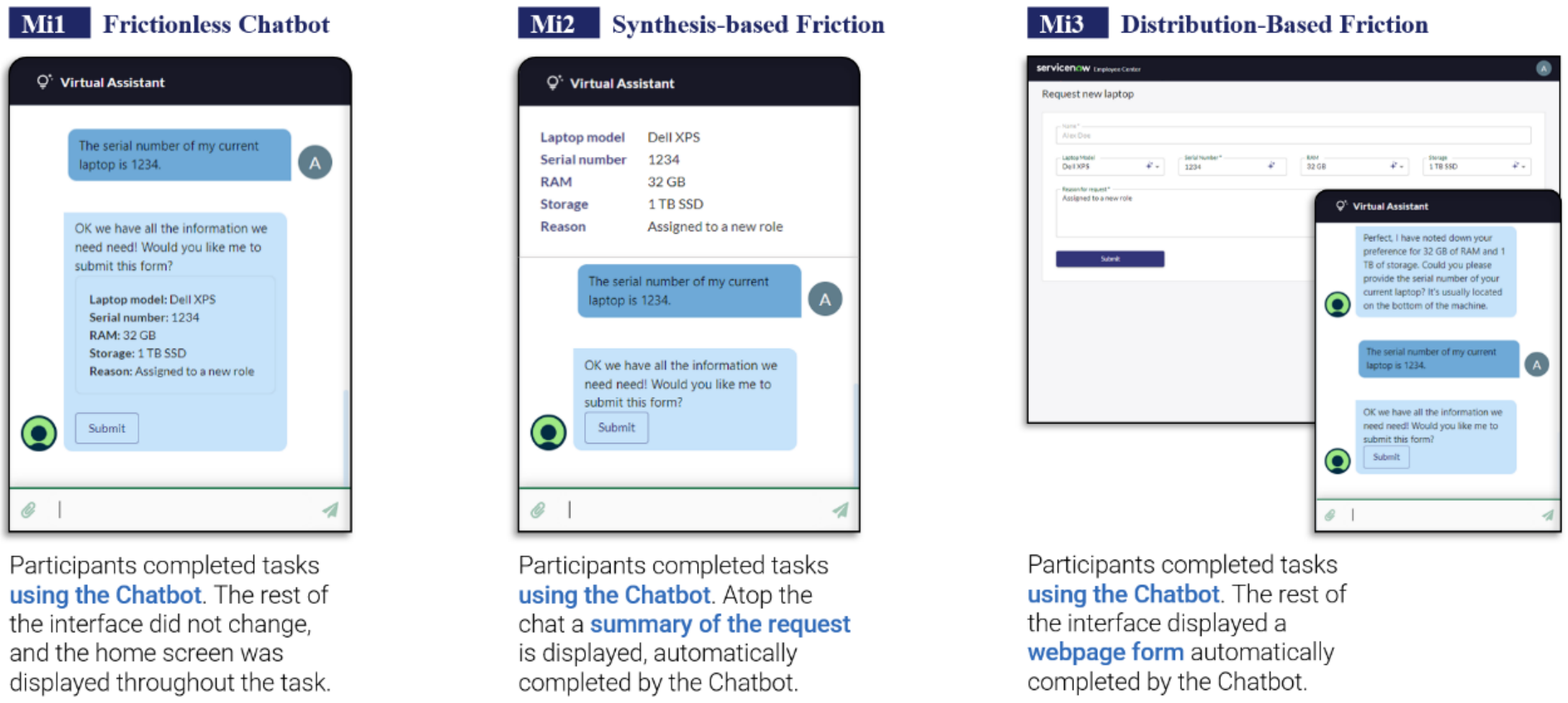

*Note.* The three AI interaction modalities. Mi1 (frictionless chatbot), Mi2 (synthesis-based friction), and Mi3 (distribution-based friction). The control condition used the same intranet interface with the AI deactivated.

## 3.5 Instruments and Measures

**Perceptual measures**: Perceived usefulness was measured using five items adapted from Davis (1989); confidence in the system and trust with items adapted from Falconnet et al. (2023), both on 7-point Likert scales; and sense of agency with items adapted from Metcalfe and Greene (2007) using a 100-point unidimensional scale. Perceived cognitive load was measured with the NASA-TLX (Hart & Staveland, 1988). Internal consistency is reported in Section 4.1. Full item wording is provided in Appendix A.

**Behavioural measures**: Task performance was operationalised as completion time in milliseconds from task onset to submission confirmation.

**Pupillometry**: Pupil diameter was recorded at 60 Hz using a Tobii Pro eye tracker with Tobii Pro Lab software (Tobii AB, Stockholm, Sweden). The task load pupillary response was computed as a change from a 90-second pre-task baseline; the adjusted change in mean pupil diameter per task provided a continuous index of cognitive effort (Beatty, 1982; Krejtz et al., 2018). Binocular dilation was averaged across eyes where both were tracked (Cagiltay & Dalveren, 2019). Illuminance was measured with an Arduino light-dependent resistor (photoresistor). The experiment took place in a light-controlled room with an ambient value of 19.97 lx. Screen luminance was measured at a distance of 70 cm and a height of approximately 1 m, representing a seated participant of average height; the default screen brightness at idle and during baseline measurement was 1.59 lx. No luminance changes occurred between conditions.

**Electroencephalography**: EEG was recorded from a 32-channel montage (Brainvision, Morrisville, NC, United States) following the International 10–20 system (Jasper, 1958) at 1000 Hz, downsampled to 500 Hz. Data were bandpass filtered from 0.5 to 50 Hz, with a notch filter at 60 Hz for line noise and re-referenced using the average. All preprocessing and analysis were performed using MNE-Python (version 3.10) (Gramfort, 2013). Preprocessing was limited to manually removing epochs of 1 second with artefacts exceeding 150 uV, based on visual inspection (Delorme, 2023). Given that task completion time varied across conditions, analysis windows were equalised by truncating each condition to the shortest observed duration. This procedure is not neutral with respect to our hypotheses: truncation removes late-task activity disproportionately from participants with longer completion times. Its implications are considered in Section 5.

## 3.6 Data Analysis

### *3.6.1 Data treatment*

Data exclusions were applied at the task-level rather than the participant level. As each participant completed the control condition alongside one AI modality, excluding a participant entirely due to one failed task would have discarded otherwise valid data. Trials were therefore excluded when the task was not successfully completed, retaining all other usable data. As a result, although the sample comprised 32 unique participants, group sizes vary by dependent variable. For perceptual measures and EEG data, sample sizes were MiC = 30, Mi1 = 9, Mi2 = 11, and Mi3 = 11. Task completion time was derived from the pupillometry timeseries; consequently, both behavioural and pupil measures were further reduced due to signal loss, yielding sample sizes of MiC = 23, Mi1 = 7, Mi2 = 7, and Mi3 = 6.

### *3.6.2 Hypothesis testing*

Perceptual, behavioural, and cognitive load hypotheses were tested using mixed-effects ANOVA/linear-effects (Tukey-adjusted) models in R (version 4.2.1), with interaction modality (Mi) as the fixed factor and participants as a random effect, where applicable. Specifically, dependent variables derived from ordinal composite scales were analysed using Aligned Rank Transform (ART) mixed ANOVA models (Wobbrock et al., 2011), which permit nonparametric-equivalent inference within a factorial mixed-model framework while preserving interaction terms. Omnibus tests were evaluated using Type III sums of squares. Task completion time was analysed using a linear mixed model, with participant modelled as a random intercept. It was modelled in log-transformed form to address right skewness, thereby improving residual diagnostics.

For each dependent variable, two planned, orthogonal contrasts were performed following the omnibus test: (1) the no-AI condition (MiC) versus the pooled AI conditions (Mi1, Mi2, Mi3) and (2) the frictionless AI condition (Mi1) versus the pooled friction AI conditions (Mi2, Mi3). All pairwise comparisons across the four modalities were also examined post hoc using Tukey-adjusted contrasts on estimated marginal means. Effect sizes are reported as partial eta-squared for the omnibus tests, marginal $R^2$ for the LMM omnibus test, and Cohen’s *d* for all planned contrasts and pairwise comparisons.

### *3.6.3 Neurophysiological analysis*

Neurophysiological analysis was conducted using ROI-based spectral (bandpower) analysis, with means comparisons and functional connectivity. Spectral features were extracted by applying a Hilbert transform to obtain the band power in five frequency bands: delta (0.5–4

Hz), theta (4–8 Hz), alpha (8–12 Hz), beta (15–30 Hz), and gamma (30–49 Hz) (Bruns, 2004). However, only theta, alpha, and beta bands were considered in the analysis. Specifically, band power was estimated at each of the 32 electrodes and then averaged within 17 modified anatomically defined scalp regions of interest (ROIs) covering frontal, frontocentral, sensorimotor, central, centroparietal, temporal, parietal, and occipital territories, as shown in Appendix B (Okamoto et al., 2004). Spectral hypotheses (H8a, H8b, H8c) were tested using the same three-tier contrast structure applied to relative band power in each region of interest and evaluated using ART ANOVA (Tukey-adjusted) models (Wobbrock et al., 2011), consistent with the analytical approach used elsewhere in this study.

Functional connectivity was estimated from the cleaned data using amplitude envelope correlation (AEC) based on the analytical signal derived via Hilbert transform (Bastos & Schoffelen, 2015; Bruns, 2004; He et al., 2019; Miljevic et al., 2022; Nunez et al., 1997). After bandpass filtering, instantaneous amplitude envelopes were extracted, and pairwise correlations were computed across all sensor pairs within each band. These values were averaged into the 17 non-overlapping scalp ROIs defined on the 10-20 montage, with between-ROI connectivity defined as the mean off-diagonal within-ROI correlation. Condition differences in ROI edges were assessed using Fisher z-transformed AEC values and paired sign-flipped permutation t-tests ($n = 1000$ permutations; (Maris & Oostenveld, 2007) contrasting each modality (MiC, Mi1, Mi2, Mi3) with its paired counterpart. Edges with FDR-corrected permutation $p < .05$ were treated as significant for chord-diagram visualisation, yielding condition- and band-specific maps of coherent network structure under manual versus AI-mediated task performance (Faskowitz et al., 2020).

# 4. Results

## 4.1 Preliminary analyses

Means and standard deviations for all perceptual variables by Mi condition are presented in Table 1. Across conditions, self-reported cognitive load (TLX) was notably lower for Mi2 ($M = 4.17$, $SD = 2.37$) compared to all other conditions.

Spearman correlations among the dependent variables are presented in Figure 3. Perceived usefulness, confidence and trust were moderately intercorrelated ($r_s = .49$ to $.76$, all $p$s $< .01$), reflecting their shared grounding in positive AI appraisal. Trust in AI and sense of agency were positively correlated ($r_s = -.36$, $p = .022$), while TLX was negatively correlated with all three appraisal constructs ($r_s = -.36$ to $-.49$, all $p$s $< .05$) and with sense of agency ($r_s = -.43$, $p = .003$), indicating that higher cognitive load was associated with less favourable perceptions of the AI system and a lower sense of control. Pupil dilation and task completion time showed no significant correlations with any other variables.

Internal consistency was sufficient for both multi-item composites as measured by Cronbach’s alpha (see Appendix A). Perceived usefulness demonstrated high reliability ($\alpha = .93$), as did the NASA-TLX ($\alpha = .86$).

**Table 1.**

*Descriptive Statistics M(SD) for Perceptual Variables by Mode of Interaction.*

| | **MiC** (n = 30) | **Mi1** (n = 9) | **Mi2** (n = 11) | **Mi3** (n = 11) |
| --- | --- | --- | --- | --- |
| **Perceived Usefulness** | 5.03 (± 1.00) | 5.42 (± 0.946) | 5.71 (± 1.28) | 4.73 (± 1.55) |
| **Confidence** | 5.50 (± 1.17) | 6.11 (± 0.782) | 6.18 (± 0.751) | 5.91 (± 1.22) |
| **Trust** | 5.33 (± 1.35) | 6.11 (± 0.601) | 6.27 (± 0.647) | 5.55 (± 1.69) |
| **Sense of Agency** | 81.2 (± 18.9) | 81.7 (± 19.1) | 76.7 (± 29.5) | 73.2 (± 24.0) |
| **NASA-TLX** | 14.4 (± 12.3) | 11.0 (± 9.30) | 4.17 (± 2.37) | 18.4 (± 15.3) |

**Figure 3.**

*Spearman Rank Correlations for Dependent Variables*

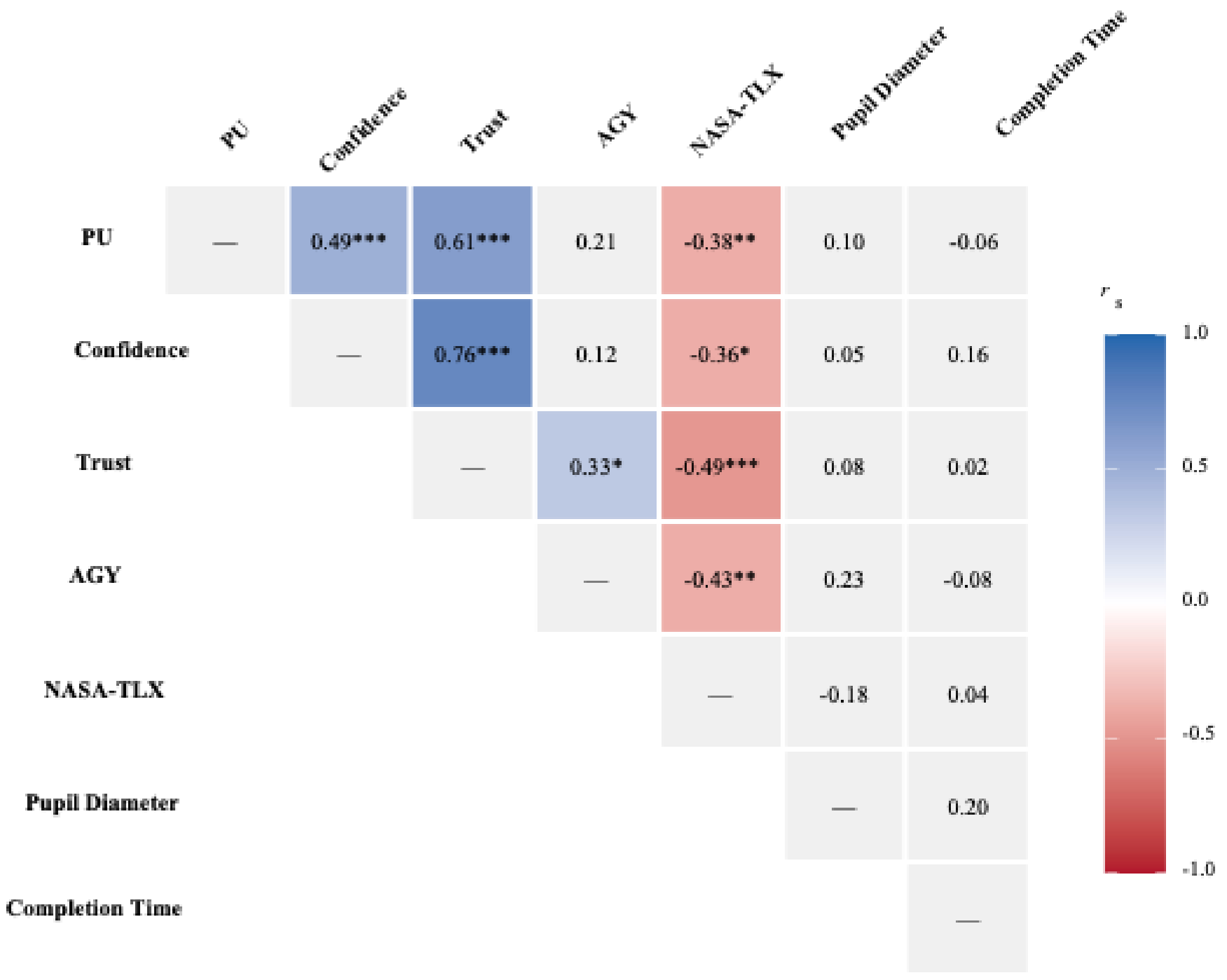

**Note.** Upper triangle shown. Grey cells: $p > .05$. * $p < .05$ ** $p < .01$ *** $p < .001$. PU = Perceived usefulness, AGY = Sense of agency.

## 4.2 Perceptual and Behavioural Results

### *4.2.1 Perceived Usefulness (H1)*

A mixed-effects aligned rank transform model revealed no significant effect of Mi condition on perceived usefulness, $p = .086$, $\eta_p^2 = .14$. Planned contrasts indicated that AI-assisted conditions (Mi1, Mi2, Mi3) did not differ significantly from the no-AI control in perceived usefulness, $p = .160$, $d = 0.55$, nor did friction-augmented modalities (Mi2, Mi3) differ from the frictionless chatbot, $p = .578$, $d = -0.15$, with the effect in the opposite direction to that predicted. Pairwise comparisons revealed no differences between any individual Mi conditions. There is insufficient evidence to support H1a, H1b and H1c.

### *4.2.2 Confidence (H2)*

A mixed-effects aligned rank transform model revealed a medium but non-significant effect of Mi condition on confidence, $p = .125$, $\eta_p^2 = .12$. Planned contrasts indicated that AI-assisted conditions (Mi1, Mi2, Mi3) reported significantly higher confidence than the no-AI control $t(28.2) = 2.39$, $p = .024$, $d = 0.90$, supporting H2a. Friction-augmented modalities (Mi2, Mi3) did not differ from the frictionless chatbot, $p = .941$, $d = 0.02$, therefore H2b is not supported. Pairwise comparisons revealed no significant differences between any individual Mi conditions, failing to support H2c. However, MiC vs. Mi2 showed the largest separation ($d = -.62$), suggesting the confidence advantage of AI-assisted conditions may be more pronounced for this friction modality.

### *4.2.3 Trust in AI (H3)*

A mixed-effects ART model examining the effect of Mi condition on trust revealed a significant omnibus effect, $F(3, 39.75) = 3.96$, $p = .015$, $\eta_p^2 = .23$. Planned contrasts supported H3a, where AI-assisted conditions reported significantly higher trust than the no-AI control, $t(27.6) = 3.09$, $p = .005$, $d = 1.18$. In contrast, H3b is not supported. Friction-augmented modalities did not differ significantly from the frictionless chatbot, $p = .979$, $d = -0.01$. Pairwise comparisons revealed a significant difference between MiC and Mi2 $t(39.3) = -3.02$, $p = .022$, $d = -0.96$, indicating that the friction modality drove the largest trust advantage over the no-AI control. No other pairwise comparison indicated significant differences; therefore, H3c is not supported.

### *4.2.4 Sense of Agency (H4)*

A mixed-effects ART model examining the effect of Mi condition on sense of agency failed to identify a significant omnibus effect, $p = .876$, $\eta_p^2 = .02$. Planned contrasts did not support H4a: AI-assisted conditions did not significantly differ from the no-AI control in sense of agency, $p = .631$, $d = -0.18$. In addition, H4b was not supported, where friction-augmented modalities did not differ from the frictionless chatbot, $p = .671$, $d = -0.12$. Pairwise comparisons revealed no significant differences between any individual Mi conditions, indicating that sense of agency was essentially equivalent across all conditions; thus, H4c was not supported.

### *4.2.5 Task Performance (H5)*

A linear mixed model examining the effect of Mi on task performance operationalized as completion time revealed a significant omnibus effect, $F(3, 35.31) = 4.74$, $p = .007$, with Mi condition explaining 20% of the variance (marginal $R^2 = .20$, conditional $R^2 = .42$). Contrary to H5a, AI-assisted conditions took significantly longer to complete the task than the no-AI control $t(25.7) = 3.04$, $p = .005$, $d = 1.20$. H5b is also not supported as friction-augmented modalities did not take significantly longer than the frictionless chatbot, $p = .134$, $d = -0.44$, and notably, the direction was opposite to that predicted. Tukey-adjusted pairwise comparisons indicated that MiC was significantly faster than the frictionless chatbot $t(37.3) = -3.04$, $p = .022$, $d = -0.99$. H5c was not supported as no other pairwise comparisons reached significance.

### *4.2.6 Perceived Cognitive Load (H6)*

A mixed-effects ART model on perceived cognitive load revealed a significant omnibus effect, $F(3, 36.74) = 4.47$, $p = .009$, $\eta_p^2 = .27$. Planned contrasts supported H6a: AI-assisted conditions reported significantly lower cognitive load than the no-AI control, $t(27.2) = -2.32$, $p = .028$, $d = -0.89$. Pairwise comparisons on TLX revealed significant differences between MiC and Mi2, $t(36.7) = 3.15$, $p = .016$, $d = 1.04$, and Mi2 differed from Mi3 $t(44.1) = -2.81$, $p = .036$, $d = -0.85$, supporting H6c

### *4.2.7 Experienced Cognitive Load (H7)*

A mixed-effects ART model on pupil dilation similarly revealed a significant omnibus effect, $F(3, 23.9) = 7.47$, $p < .001$, $\eta_p^2 = .48$. Planned contrasts revealed AI-assisted conditions exhibited significantly larger pupil dilation than MiC, $t(19.7) = 3.89$, $p < .001$, $d = 1.75$, though in the direction opposite to that predicted; H7a was therefore not supported. Results do not support H7b as friction-augmented modalities did not differ significantly from the frictionless chatbot on pupil dilation, $p = .659$, $d = -0.18$. Pairwise comparisons revealed the largest separation was between MiC and Mi2, $t(23.9) = -4.04$, $p = .003$, $d = -1.65$, with MiC and Mi1 trending in the same direction, $p = .069$, $d = -1.09$. H7c was not supported as no other pairwise comparisons reached significance on either measure.

Complete results for planned contrasts and pairwise comparisons can be found in Appendix C. Additionally, a summary of results by hypothesis is located in Appendix D.

## 4.3 EEG Results

### *4.3.1 Band power*

*Omnibus all*

Analysis of band power followed the same ART ANOVA procedure described in section 3.6.2 for each ROI and frequency band. Full omnibus results are reported in Appendix E. Effects significant at $p < .01$ were obtained in the alpha band at the frontal midline, $F(3, 22) = 12.31$, $p < .001$, $\eta_p^2 = .63$; right centroparietal, $F(3, 22) = 8.08$, $p < .001$, $\eta_p^2 = .52$; right parietal, $F(3, 22) = 15.92$, $p < .001$, $\eta_p^2 = .68$; occipital, $F(3, 22) = 29.37$, $p < .001$, $\eta_p^2 = .80$; parieto-occipital, $F(3, 22) = 12.36$, $p < .001$, $\eta_p^2 = .63$; left centroparietal, $F(3, 22) = 70.57$, $p < .001$, $\eta_p^2 = .91$; left central, $F(3, 22) = 6.50$, $p = .003$, $\eta_p^2 = .47$; and left frontocentral, $F(3, 22) = 5.80$, $p = .004$, $\eta_p^2 = .44$. In the beta band, effects significant at $p < .01$ were obtained at the occipital, $F(3, 22) = 47.61$, $p < .001$, $\eta_p^2 = .87$; right frontocentral, $F(3, 22) = 13.28$, $p < .001$, $\eta_p^2 = .64$; right central, $F(3, 22) = 6.07$, $p = .004$, $\eta_p^2 = .45$; left centroparietal, $F(3, 22) = 9.88$, $p < .001$, $\eta_p^2 = .57$; and left frontocentral, $F(3, 22) = 5.66$, $p = .005$, $\eta_p^2 = .44$. In the theta band, a significant effect was obtained at the central midline, $F(3, 22) = 9.47$, $p < .001$, $\eta_p^2 = .56$, and a notable effect for frontal midline Theta, $F(3, 22) = 2.15$, $p = .123$, $\eta p^2 = .23$. Additional effects significant at $p < .05$ and associated with large effect sizes were obtained for beta at the frontal midline, $F(3, 22) = 3.99$, $p = .021$, $\eta_p^2 = .35$; beta at the right frontal, $F(3, 22) = 4.28$, $p = .016$, $\eta_p^2 = .37$; alpha at the right frontocentral, $F(3, 22) = 3.18$, $p = .044$, $\eta_p^2 = .30$; theta at the right centroparietal, $F(3, 22) = 3.21$, $p = .043$, $\eta_p^2 = .30$; alpha at the left parietal, $F(3, 22) = 3.07$, $p = .049$, $\eta_p^2 = .30$; beta at the parietal midline, $F(3, 22) = 3.93$, $p = .022$, $\eta_p^2 = .35$; and alpha at the central midline, $F(3, 22) = 4.45$, $p = .014$, $\eta_p^2 = .38$. The beta-band model at the central midline did not converge and is therefore not reported.

*H8a MiC vs Mi1+Mi2+Mi3*

Planned contrasts comparing MiC with the combined Mi1, Mi2, and Mi3 conditions are reported in Appendix E. Two contrasts reached significance: theta at the left frontocentral ROI, $b = --16.79$, $SE = 7.21$, $t(22) = -2.33$, $p = 0.03$, $d = -0.99$ and beta at the central midline, $b = -12.68$, $SE = 4.46$, $t(22) = -2.84$, $p = 0.009$, $d = -1.21$. Theta at the right centroparietal ROI, $b$ $= -14.30$, $SE = 7.35$, $t(22) = -1.95$, $p = .065$, $d = -0.83$, did not reach significance yet demonstrated a large effect size.

*H8b Mi1 vs Mi2+Mi3*

Planned contrasts comparing Mi1 with the combined Mi2 and Mi3 conditions are reported in Appendix E. Contrasts significant at $p < .01$ were obtained for alpha at the right parietal, $b = 22.86$, $SE = 5.88$, $t(22) = 3.89$, $p < .001$, $d = 1.66$; alpha at the left centroparietal, $b = 21.63$, $SE = 5.30$, $t(22) = 4.08$, $p < .001$, $d = 1.74$; alpha at the left central, $b = 21.03$, $SE = 6.76$, $t(22) = 3.11$, $p = .005$, $d = 1.33$; alpha at the right centroparietal, $b = 16.49$, $SE = 5.66$, $t(22) = 2.91$, $p = .008$, $d = 1.24$; and theta at the central midline, $b = -17.47$, $SE = 5.41$, $t(22) = -3.23$, $p = .004$, $d = -1.38$. Further contrasts significant at $p < .05$ and associated with large effect sizes were obtained for alpha at the parieto-occipital, $b = 24.87$, $SE = 9.40$, $t(22) = 2.64$, $p = .015$, $d = 1.13$; alpha at the frontal midline, $b = 21.03$, $SE = 8.68$, $t(22) = 2.42$, $p = .024$, $d = 1.03$; alpha at the parietal midline, $b = 15.07$, $SE = 6.33$, $t(22) = 2.38$, $p = .026$, $d = 1.01$; alpha at the central midline, $b = 11.77$, $SE = 5.18$, $t(22) = 2.27$, $p = .033$, $d = 0.97$; alpha at the left frontocentral, $b = 14.09$, $SE = 6.71$, $t(22) = 2.10$, $p = .047$, $d = 0.90$; and theta at the right frontocentral, $b = -13.95$, $SE = 6.62$, $t(22) = -2.11$, $p = .047$, $d = -0.90$.

*H8c MI2 vs MI3*

Pairwise contrasts between Mi2 and Mi3 are reported in Appendix E. Contrasts significant at $p < .01$ were obtained for beta at the central midline, $b = 12.15$, $SE = 2.56$, $t(22) = 4.75$, $p < .001$, $d = 2.02$; beta at the occipital, $b = 11.15$, $SE = 2.76$, $t(22) = 4.05$, $p < .001$, $d = 1.73$; beta at the right frontocentral, $b = 11.15$, $SE = 3.22$, $t(22) = 3.47$, $p = .002$, $d = 1.48$; beta at the parietal midline, $b = 7.28$, $SE = 2.31$, $t(22) = 3.15$, $p = .005$, $d = 1.34$; beta at the left frontocentral, $b = 10.93$, $SE = 3.54$, $t(22) = 3.09$, $p = .005$, $d = 1.32$; beta at the right central, $b = 11.33$, $SE = 3.74$, $t(22) = 3.03$, $p = .006$, $d = 1.29$; beta at the left centroparietal, $b = 11.23$, $SE = 3.84$, $t(22) = 2.92$, $p = .008$, $d = 1.25$; beta at the frontal midline, $b = 14.98$, $SE = 5.29$, $t(22) = 2.83$, $p = .010$, $d = 1.21$; alpha at the occipital, $b = 15.18$, $SE = 3.87$, $t(22) = 3.92$, $p < .001$, $d = 1.67$; and alpha at the frontal midline, $b = 15.78$, $SE = 5.03$, $t(22) = 3.14$, $p = .005$, $d = 1.34$. Further contrasts significant at $p < .05$ and associated with large effect sizes were obtained for beta at the right frontal, $b = 11.45$, $SE = 4.25$, $t(22) = 2.70$, $p = .013$, $d = 1.15$; beta at the right centroparietal, $b = 8.08$, $SE = 3.64$, $t(22) = 2.22$, $p = .037$, $d = 0.95$; beta at the left frontal, $b = 10.10$, $SE = 4.78$, $t(22) = 2.11$, $p = .046$, $d = 0.90$; alpha at the parieto-occipital, $b = 14.18$, $SE = 5.45$, $t(22) = 2.60$, $p = .016$, $d = 1.11$; alpha at the right frontocentral, $b = 9.93$, $SE = 3.79$, $t(22) = 2.62$, $p = .016$, $d = 1.12$; theta at the right centroparietal, $b = 10.45$, $SE = 4.22$, $t(22) = 2.48$, $p = .021$, $d = 1.06$; and theta at the left centroparietal, $b = 8.28$, $SE = 3.10$, $t(22) = 2.67$, $p = .014$, $d = 1.14$. Also, frontal midline theta was notably higher under Mi2 than under Mi3 at trend level with a large effect, $b = 12.00$, $SE = 6.17$, $t(22) = 1.94$, $p = .065$, $d = 0.83$.

Complete pairwise comparisons are reported in Appendix F.

### *4.3.2 Connectivity*

Descriptive statistics of global edge connectivity, which revealed variations across interaction conditions, are shown in Table 2. Figures 4-6 shows circular network graphs illustrating the significant ($p < 0.05$) functional brain connectivity (oAEC) across frequency bands for conditions Mi1, Mi2 and Mi3 conditions, respectfully. The Mi2 condition elicited slightly higher global mean connectivity in the alpha ($M = 0.162$, $SD = 0.055$) compared to the Mi1 condition ($M = 0.155$, $SD = 0.043$). Conversely, the Mi3 condition was characterized by a widespread, global reduction in connectivity across all analyzed frequency bands, particularly in the beta ($M = 0.063$, $SD = 0.020$) frequency range.

**Table 2.**

*Global Mean EEG Connectivity (oAEC) by AI Condition and Frequency Band*

| Condition | Frequency Band | Mean | SD |
| --- | --- | --- | --- |
| Mi1 | Alpha | 0.155 | 0.043 |
| | Beta | 0.092 | 0.033 |
| | Theta | 0.159 | 0.050 |
| Mi2 | Alpha | 0.162 | 0.055 |
| | Beta | 0.090 | 0.027 |
| | Theta | 0.151 | 0.042 |
| Mi3 | Alpha | 0.124 | 0.048 |
| | Beta | 0.063 | 0.020 |
| | Theta | 0.145 | 0.071 |

Edge-level permutation testing was performed to identify region-to-region synchronization alterations between the modified AI conditions and the Mi1. The Mi2 condition induced localized increases in alpha and beta connectivity, alongside notable decreases in theta-band connectivity. In the alpha band, significant connectivity increases were detected between the right temporal and occipital regions ($p = .032$), as well as between the right frontocentral and parieto-occipital regions ($p = .018$). Conversely, theta band connectivity exhibited significant attenuation, notably between the right frontal and parietal midline regions ($p = .003$). See Table 3 for selected results.

**Table 3.**

*Selected significant connectivity differences between Mi2 vs. Mi1*

| Band | Region A | Region B | Mean Mi2 | Mean Mi1 | $\Delta$ Mean | $p$ |
| --- | --- | --- | --- | --- | --- | --- |
| Alpha | Frontocentral Right | Parieto Occipital | 0.172 | 0.137 | 0.035 | 0.018 |
| Alpha | Temporal Right | Occipital | 0.181 | 0.129 | 0.052 | 0.032 |
| Alpha | Frontocentral Right | Parietal Left | 0.160 | 0.131 | 0.028 | 0.034 |
| Alpha | Frontal Right | Parietal Midline | 0.123 | 0.169 | -0.047 | 0.044 |
| Beta | Central Right | Frontal Left | 0.106 | 0.075 | 0.032 | 0.002 |
| Theta | Parietal Midline | Frontocentral Left | 0.116 | 0.170 | -0.053 | 0.002 |
| Theta | Frontal Right | Parietal Midline | 0.124 | 0.197 | -0.073 | 0.003 |
| Theta | Temporal Right | Parietal Midline | 0.115 | 0.183 | -0.069 | 0.012 |

Interaction with the split-task interface (distribution-based) yielded a distributed desynchronization across cortical networks compared to the frictionless chatbot as seen by significant decreases in connectivity (negative $\Delta$ Means) across alpha, beta, and theta bands. The alpha band displayed reductions, most notably between the parieto-occipital and central midline regions ($p = .001$). The beta band similarly exhibited widespread desynchronization, heavily localized to parietal networks. See Table 4 for selected results.

**Table 4.**

*Selected significant connectivity differences between Mi3 and Mi1.*

| Band | Region A | Region B | Mean Mi3 | Mean Mi1 | $\Delta$ Mean | $p$ |
|---|---|---|---|---|---|---|
| Alpha | Parieto Occipital | Central Midline | 0.091 | 0.159 | -0.068 | 0.001 |
| Alpha | Central Right | Parieto Occipital | 0.108 | 0.167 | -0.059 | 0.001 |
| Alpha | Occipital | Frontocentral Left | 0.105 | 0.158 | -0.052 | 0.002 |
| Alpha | Temporal Left | Central Left | 0.107 | 0.171 | -0.063 | 0.002 |
| Beta | Central Right | Occipital | 0.055 | 0.094 | -0.038 | 0.001 |
| Beta | Central Right | Parietal Midline | 0.045 | 0.094 | -0.048 | 0.001 |
| Beta | Frontocentral Right | Parietal Midline | 0.049 | 0.089 | -0.040 | 0.001 |
| Theta | Central Midline | Frontocentral Left | 0.125 | 0.176 | -0.051 | 0.016 |
| Theta | Central Midline | Frontal Left | 0.135 | 0.198 | -0.063 | 0.019 |

**Figure 4.**

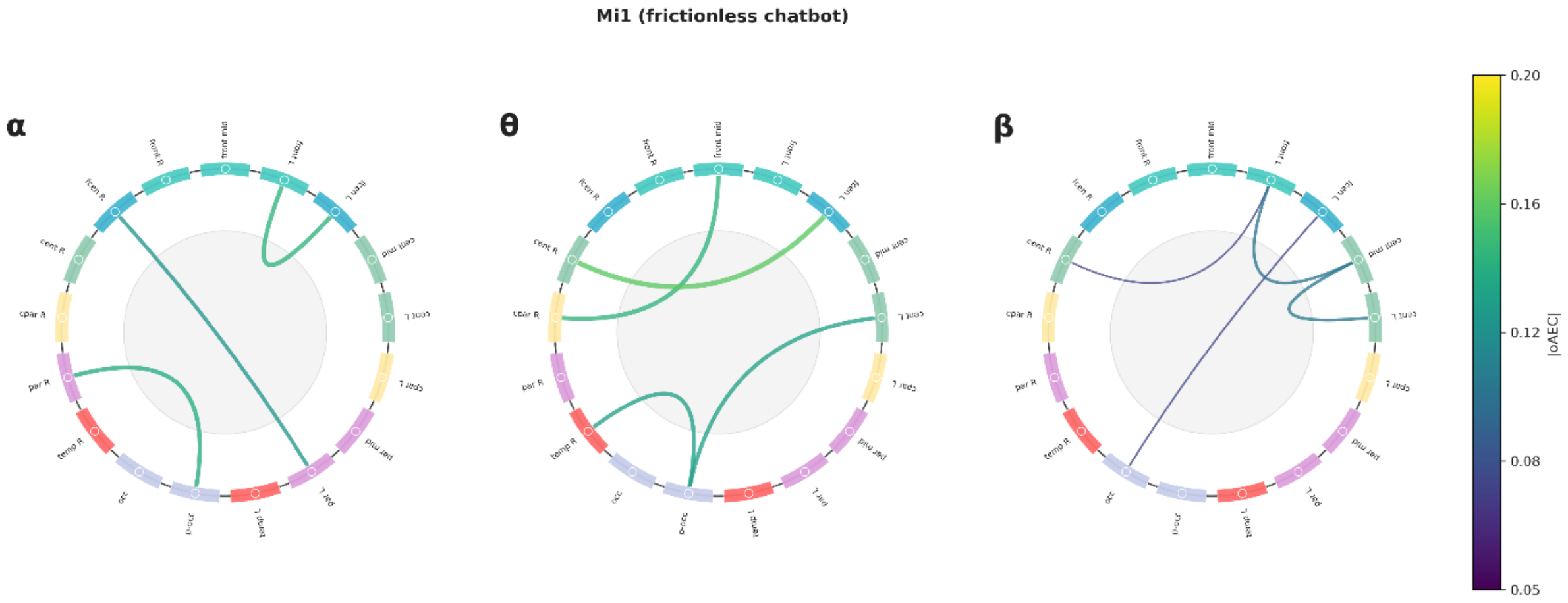

*Note.* Circular network graphs illustrating significant ($p < 0.05$) functional brain connectivity (oAEC) across alpha, beta and theta frequency bands during the frictionless chatbot condition.

**Figure 5.**

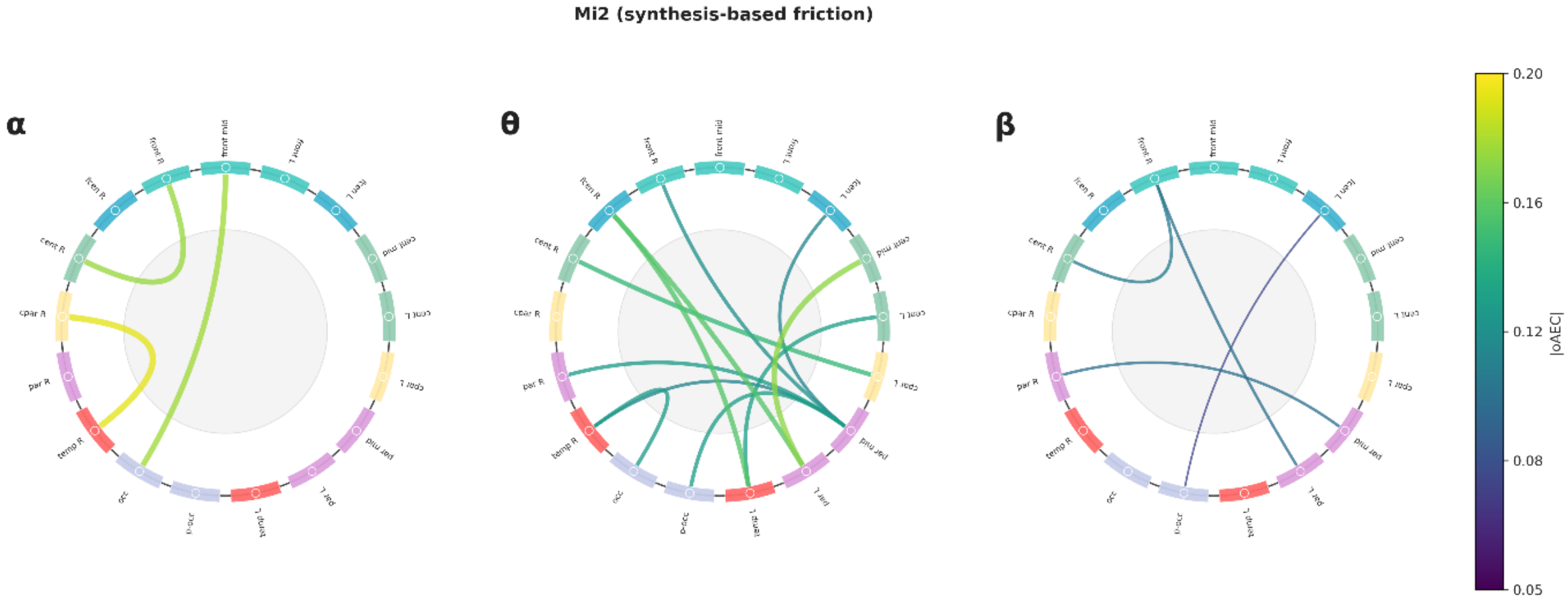

*Note.* Circular network graphs illustrating significant ($p < 0.05$) functional brain connectivity (oAEC) across alpha, beta and theta frequency bands during the synthesis-based friction condition.

**Figure 6.**

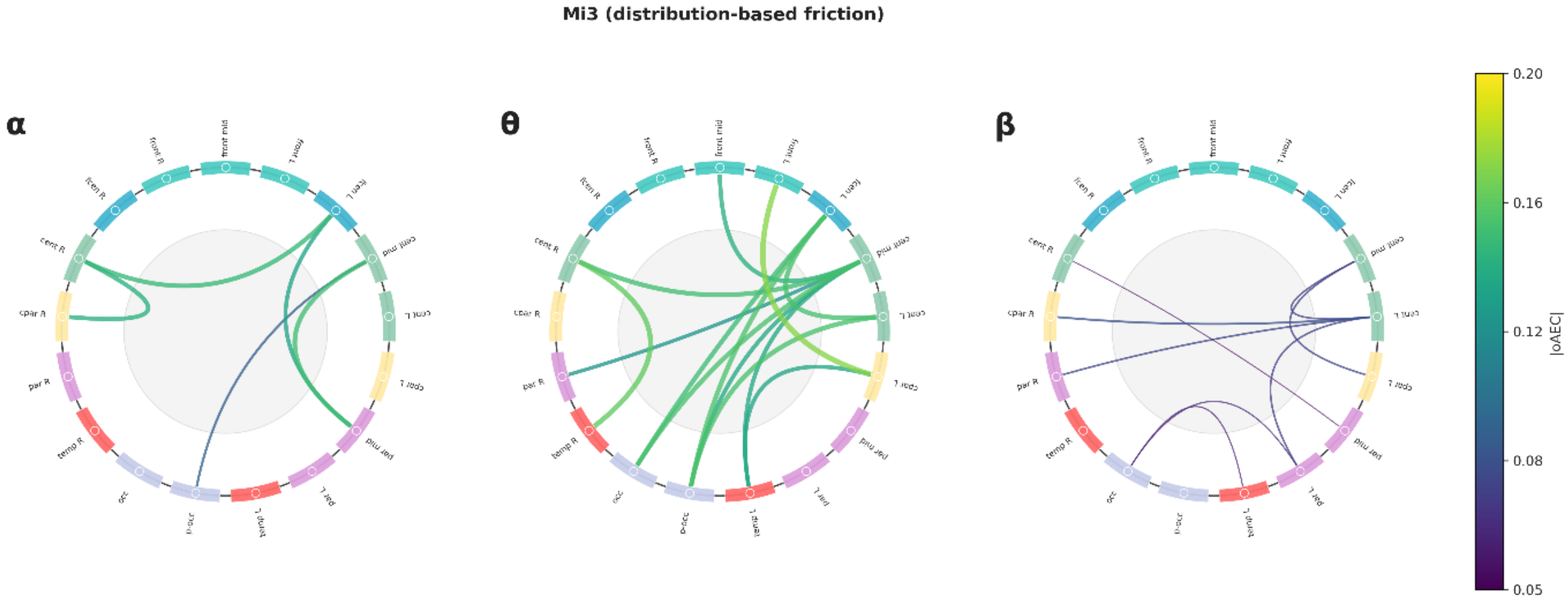

*Note.* Circular network graphs illustrating significant ($p < 0.05$) functional brain connectivity (oAEC) across alpha, beta, and theta frequency bands during the distribution-based friction condition.

# 5. Discussion

This study examined whether the character of intentional friction embedded within generative AI interaction influences users’ perceptions, task performance, cognitive demand, and neurophysiological processing. Three results across the AI interaction modalities, frictionless (Mi1), synthesis-based (Mi2), and distribution-based (Mi3), converge on an answer. First, AI assistance altered users’ appraisal of the task more consistently than it improved their performance of it. While confidence and trust rose relative to manual completion, perceived usefulness and sense of agency did not differ, and AI assistance increased rather than reduced completion time. Second, treating intentional friction as a pooled design category yielded no useful account of its effects since the friction-augmented modalities were largely indistinguishable from the frictionless chatbot on perceptual and behavioural outcomes. Third, and more consequentially, the two friction designs were not cognitively equivalent. Synthesis-based and distribution-based friction differed in perceived workload and produced contrasting spectral and connectivity profiles.

Taken together, these findings support a structural rather than purely quantitative explanation of interaction friction. Existing research largely approaches friction as a quantity to be calibrated as a cost-benefit ratio, balancing additional cognitive effort against behavioural benefit (Chen & Schmidt, 2024; Cox et al., 2016; Mejtoft et al., 2019). The present findings suggest that which cognitive processes are required to overcome friction matters as much as how much of it there is. By design, the synthesis-based modality externalized the developing task representation in a consolidated form that users could reconcile with their own understanding before proceeding. The distribution-based modality required information to be managed across parallel representations without an equivalent integrative scaffold, a configuration associated with split attention and information-integration costs (Pouw et al., 2019). The distinction is thus between friction that creates a bounded object for evaluation and friction that principally creates coordination demand.

This distinction supports a stronger reading of what it means for an AI interface to “make the user think”, or to hold the user accountable for AI decisions. Critical thinking involves deliberate evaluation, systematic integration of information, and analytical reasoning forming judgement, and it should not be equated with cognitive effort itself (Korosec-Serfaty et al., 2026). Korosec-Serfaty et al. (2026) demonstrate that under conditions of consistently reliable AI, minimally reconstructive explanations can support analytical reasoning by providing enough structure to scaffold interpretation while leaving the substantive cognitive work to the user. The synthesis-based modality is not an explanation of AI reasoning but embodies a related principle: the system structures available information without automatically completing the act of reconciliation. We refer to this retained cognitive operation as *deliberative reconciliation*.

This study did not measure critical thinking directly and cannot establish that synthesis-based friction caused critical thought. The multimethod pattern of responses is nonetheless consonant with its component cognitive processes. Convergence across perceived workload, pupil dilation, spectral activity, and connectivity supports this interpretation and follows the NeuroIS principle that cognition is best inferred from complementary measures (Dimoka et al., 2012; Riedl & Léger, 2016). Mi3 imposed greater perceived workload without a proportional enhancement of the neurophysiological profile observed under Mi2. Whether the demand an interface imposes is organised around information that is decision-relevant for the user to assess is of importance.

## 5.1 AI Assistance: perceptions and performance

AI assistance increased confidence and trust (H2a, H3a) relative to manual performance, consistent with prior work on automation reliance under perceived reliability (Chong et al., 2022; Lee & See, 2004). Usefulness and sense of agency did not differ significantly (H1a, H4a), indicating a selective rather than global shift in the experience of AI assistance. The trust comparisons require careful interpretation, given that in automation research, the key issue is calibration, rather than magnitude (Lee & See, 2004; Parasuraman & Manzey, 2010). System reliability was high in the present study, thus elevated trust is not evidence of miscalibration. It establishes a stable baseline in which users had little reason to question system outputs. See Figure 7 for the validated model.

Contrary to the prediction (H5a) that AI delegation would accelerate task completion (Hemmer et al., 2023; Peng et al., 2023), AI-assisted participants took longer than those completing the task manually, most clearly under the frictionless chatbot. Conversational task coordination costs, including information exchange, confirmation, and closure criteria, may offset any gains from automation. The Mi2 condition adds context to this. The added representation step did not increase completion time, suggesting that introducing a decision-relevant checkpoint need not incur a temporal cost. This aligns with the desirable difficulty framework, in which the quality and fluency of processing are separable (Bjork & Bjork, 2011; Bjork, 1994), though learning outcomes were not assessed.

Efficiency is therefore an incomplete design criterion. Frictionless systems reduce interruptions but may also reduce opportunities for evaluation, encouraging automatic acceptance of outputs (Kahneman, 2011). From an HCAI perspective, the design question concerns which cognitive roles remain with the human, not how much effort has been removed (Shneiderman, 2022).

## 5.2 Moving from friction quantity to deliberative reconciliation

The pooled friction contrasts provide limited evidence for treating intentional friction as a single construct (H1b-H6b). Across behavioural and subjective measures, Mi2 and Mi3 were largely indistinguishable from the frictionless condition, which, taken alone, would suggest that adding friction had no systematic effect. The direct comparison between the two friction designs indicates otherwise: perceived workload was significantly higher under distribution-based than synthesis-based friction despite the absence of a pooled friction effect, and the two produced substantially different spectral and connectivity profiles. Aggregation obscured a structural difference, consistent with predictive processing accounts distinguishing resolvable from unresolvable representational demands (Bubic et al., 2010; Clark, 2013; Friston, 2010).

We propose that this distinction can be understood in terms of the kind of cognitive work each friction interface demands. Mi2 created what could be termed epistemic work: a consolidated representation that invites comparison between system output and user intent. Through the lens of predictive processing, this is a controlled mismatch requiring evaluation and potential updating of internal models (Clark, 2013); the question posed to the user is whether the representation matches what they need. Mi3 created a structurally different demand by maintaining distributed information across conversational and task representations, requiring users to switch attention without a consolidated view. Research on split attention shows that spatially separated information increases integration demands, as cognitive resources are needed to manage multiple sources (Pouw et al., 2019). These differences help explain why Mi3 increased workload without producing the same neurophysiological signature observed under Mi2.

The work of Korosec-Serfaty et al. (2026) provides a useful parallel: minimal explanations enhance analytical reasoning not by increasing information but by structuring it, thereby leaving the interpretive work to the user. The shared principle is preservation of cognitive responsibility rather than completeness. Intentional friction, on this reading, functions to preserve a cognitively meaningful operation rather than to increase difficulty. In Mi2, that operation is deliberative reconciliation: the comparison of system representations with internal intent before action.

## 5.3 Cognitive load and processing organisation

Subjective and physiological measures of cognitive demand diverged across conditions. AI assistance reduced self-reported workload relative to manual completion while increasing task-evoked pupil dilation. Such divergence need not indicate measurement inconsistency: subjective and physiological indices dissociate when demands differ in their allocation or organisation and are therefore better treated as complementary rather than interchangeable (Kosch et al., 2023; Yeh & Wickens, 1988).

Condition-level patterns illustrate this. Mi2 combined the lowest reported workload with the largest pupillary response, whereas Mi3 produced the highest reported workload with substantially smaller dilation. Greater perceived difficulty was therefore not accompanied by proportionally greater physiological mobilisation. The distinction between cognitive magnitude and processing organisation follows: Mi3 imposed a greater subjective burden, while Mi2 elicited substantial physiological engagement despite being experienced as comparatively undemanding. Pooling the two friction conditions obscures this, since their profiles are opposing rather than additive.

The pupillometry literature constrains how this pattern can be interpreted. Pupil dilation increases with cognitive resource mobilisation but may plateau or decline as demands approach or exceed available capacity (Granholm et al., 1996; Kosachenko et al., 2023; Peavler, 1974). Smaller dilation therefore cannot be read as lower demand, just as larger dilation cannot establish deeper processing. The available inference is that Mi2 and Mi3 organised cognitive demand differently. That difference bears on critical engagement, which depends on structured attention, evaluation, and integration rather than maximal effort (Korosec-Serfaty et al., 2026). Mi2 provided a bounded representation around which such processing could be organised, whereas Mi3 distributed information across parallel representations, consistent with the integration costs associated with split attention (Chandler & Sweller, 2011; Pouw et al., 2019).

This interpretation is offered cautiously. Pupillometry cannot identify the content or quality of cognition, and novelty-related arousal may have contributed to the larger responses observed under AI interaction. The combination of low perceived workload and strong physiological mobilisation under synthesis-based friction (Mi2) is nonetheless consistent with focused engagement rather than diffuse cognitive burden. The accompanying frontal-theta pattern provides a further test of this interpretation and is considered in the following section.

**Figure 7.**

*Validated Hypothesis Model*

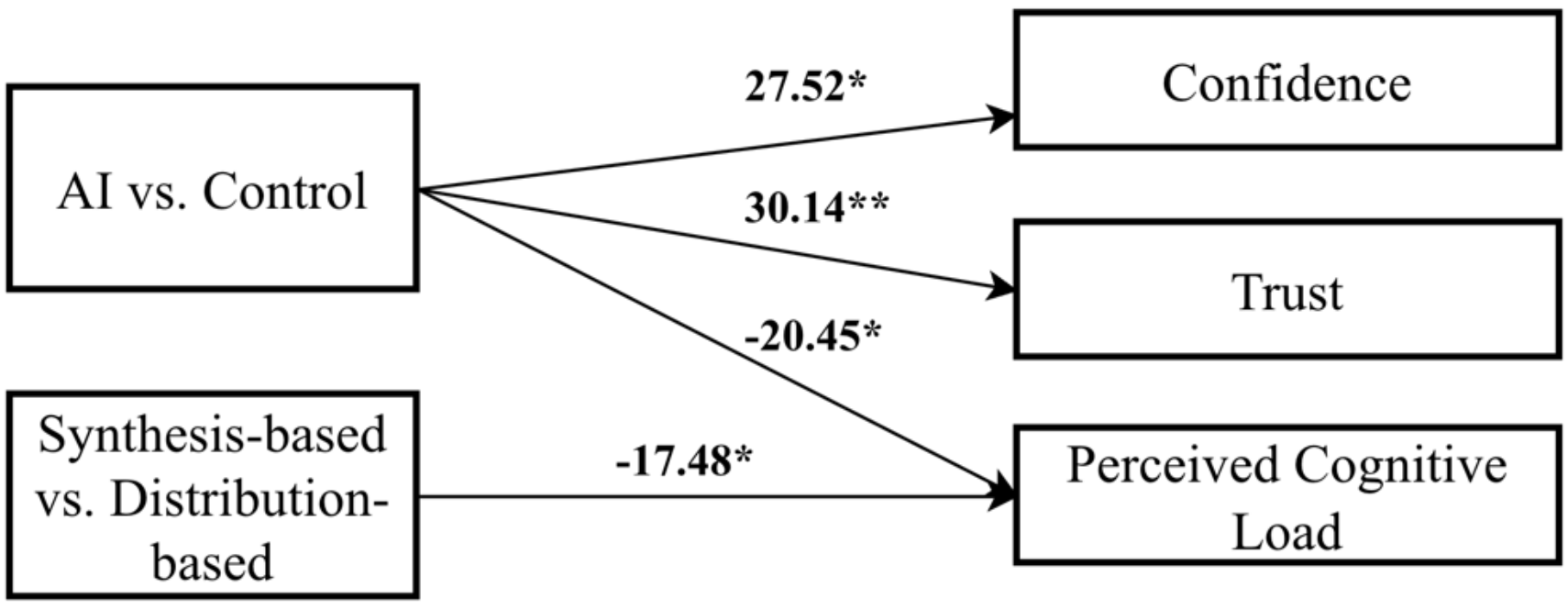

*Note.* Validated model retaining only significant hypotheses.

## 5.4 Neurophysiological differences of cognitive engagement

The EEG results bear on the structural differences outlined in Section 2.4. Rather than a uniform increase in cognitive demand, the spectral findings suggest that the interaction modalities differed in how processing was organised, as H8 anticipated. Frontal midline theta, consistently associated with working memory control, conflict monitoring, and executive regulation (Cavanagh & Frank, 2014; Jensen & Tesche, 2002; Sauseng et al., 2010), was elevated during Mi2 relative to the frictionless chatbot condition. This effect is compatible with increased executive engagement during synthesis and reconciliation. This does not demonstrate critical thinking directly but aligns with the cognitive processes that deliberate comparison and integration require.

Where the interface places the requirement for reconciliation also matters. Intentional friction is theoretically most consequential at the point where unreflective acceptance would otherwise become action, described by Chong et al. (2022) as the moment of consequential choice. Mi2 places the synthesised task representation immediately before commitment, giving users an opportunity to compare the system representation with their own understanding before proceeding. Although the EEG data are not temporally specific to that moment, the combination of interface structure and condition-level executive engagement is consistent with deliberative reconciliation embedded at a decision-relevant point rather than a general increase in cognitive effort.

The alpha and beta findings support the same structural interpretation. Alpha modulation is associated with the inhibition of irrelevant information and internally directed attention (Benedek et al., 2014; Klimesch, 1999), thus, the elevated alpha under Mi2 is compatible with selective allocation of resources during integration of the synthesised task representation. Beta activity has been linked to the maintenance and reactivation of task-relevant representations (Engel & Fries, 2010; Spitzer & Haegens, 2017); its diminished profile under Mi3 is consistent with greater difficulty maintaining a stable task representation while attention is distributed across parallel information streams, matching both its higher perceived workload and split-attention accounts (Pouw et al., 2019). These interpretations remain functional given that individual frequency bands cannot uniquely identify the psychological operations that generate them. The functional connectivity results are complementary: Mi3 showed descriptively lower global amplitude-envelope connectivity and significant reductions across several frontocentral, parietal, and occipital connections, whereas Mi2 exhibited a more localised pattern of network change. Both are consistent with qualitatively different large-scale processing organisation rather than a monotonic increase in neural activity with increasing friction (Guan et al., 2022; Hipp et al., 2012; Miljevic et al., 2022).

These findings fit differences in the organisation of cognitive engagement better than differences in its magnitude. Mi2 provided a bounded representation for reconciliation, whereas Mi3 imposed greater coordination demand across distributed representations. This pattern aligns with the predictive-processing distinction between resolvable and diffuse representational demands (Bubic et al., 2010; Clark, 2013; Friston, 2010) and grounds the critical-thinking interpretation. As Korosec-Serfaty et al. (2026) argue, critical engagement depends on preserving meaningful analytical work for the user rather than on greater cognitive effort. The present study does not establish that critical thinking occurred or judgement improved, only that synthesis-based friction may create conditions conducive to critical engagement by preserving a structured act of reconciliation at the point where evaluation can still shape consequential action.

## 5.5 Theoretical Contributions

The principal theoretical contribution of this work concerns the conceptualisation of intentional friction. Existing perspectives largely treat friction as a quantity to be calibrated, balancing additional effort against improved deliberation or reduced error (Chen & Schmidt, 2024; Cox et al., 2016; Mejtoft et al., 2019; Naiseh et al., 2021). The present findings suggest that this perspective is incomplete. Mi2 and Mi3 did not produce stronger and weaker versions of a common response; they produced distinct workload and neurophysiological profiles. Intentional friction may therefore be better characterised by the cognitive operation it requires and by where that operation occurs. Friction organised around an integrative scaffold differs theoretically from friction that primarily increases coordination demands, even though both introduce resistance into the interaction.

This yields the concept of deliberative reconciliation: the comparison of system representations with internal intent before action. Predictive-processing theory explains why bounded, resolvable discrepancies may support integration rather than merely increase demand (Bubic et al., 2010; Clark, 2013; Friston, 2010), while the intentional-friction literature identifies where such an intervention belongs, at the moment where unreflective acceptance may otherwise become consequential action (Chong et al., 2021). Mi2 combines both properties, supplying a consolidated representation for reconciliation immediately before commitment. Its theoretical significance lies in preserving a reason to evaluate at a point where evaluation can still influence action.

The emerging account of critical thinking in AI-assisted interaction extends in the same direction. Critical engagement depends on preserving meaningful analytical work for the user rather than on greater cognitive effort (Korosec-Serfaty et al., 2026). The contrast between Mi2 and Mi3 supports a corresponding distinction between epistemic friction and interactional difficulty: Mi3 imposed greater perceived workload while distributing processing across parallel representations; whereas Mi2 imposed less subjective burden while producing a profile compatible with executive engagement and integration.

A further contribution concerns the distinction between cognitive quantity and cognitive organisation. Trust, confidence, usefulness, and agency differentiated little among the AI interfaces, despite substantial differences in their neurophysiological profiles. Had this study relied on perceptual measures alone, the reasonable conclusion would have been that the interaction modality mattered little. The multimethod results show instead that similar conscious appraisals can accompany different forms of cognitive processing. This finding supports the NeuroIS proposition that subjective and physiological measures are complementary (Dimoka et al., 2012; Riedl & Léger, 2016), and suggests that conventional workload assessment is particularly limited when the outcome of theoretical interest is how cognition is organised rather than how demanding it feels (Dehais et al., 2020; Kosch et al., 2023).

These distinctions strengthen the governance rationale for intentional friction. Given that system reliability was held constant, the present study cannot establish whether trust was appropriately calibrated or whether friction improved calibration (Lee & See, 2004). It does show that comparable levels of reported trust can coexist with different patterns of cognitive engagement. Consequently, trust magnitude alone cannot establish whether human oversight is cognitively substantive or merely procedural. On this view, intentional friction is not only an ergonomic intervention but also a candidate mechanism for sustaining meaningful human participation in AI-mediated decision-making, holding the cognitive effort of evaluation at the juncture where the human remains able and accountable to act on it.

## 5.6 Implications for practice

For AI interaction design, the findings suggest introducing friction selectively. The practical question concerns what cognitive contribution should remain with the user and where it should occur, not how much friction to add. In consequential workflows, friction is likely to be most useful immediately before commitment, where users can still inspect, reconcile, and reject an AI-mediated representation (Chong et al., 2021). This shifts design attention from increasing effort to creating decision-relevant checkpoints.

The synthesis-based modality offers one candidate implementation. Mi2 transformed the preceding interaction into a consolidated representation before task completion, giving users an explicit reference against which to compare their understanding. This step was not associated with a measurable increase in completion time and was accompanied by low perceived workload alongside evidence of cognitive engagement. This study does not establish Mi2 as optimal, but the pattern indicates that organisations can retain opportunities for substantive human evaluation without compromising usability or efficiency. Summaries and confirmation views should therefore be designed to support verification rather than to restate or further automate the AI’s conclusions. Additional structure is not inherently beneficial: the distribution-based modality produced greater perceived workload and a distinct neurophysiological profile, consistent with increased coordination demands across parallel information streams. Where conversational and structured task information must coexist, designers should ask whether the interface offers an explicit means of integrating them, since greater visibility or information density may add interactional difficulty without adding evaluative engagement.

The findings also pertain to how organisations evaluate AI interfaces. Trust, confidence, usefulness, and agency differentiated little among the AI modalities despite differences in cognitive processing, so selecting interfaces on the basis of satisfaction, perceived ease, or trust may miss whether users remain substantively engaged with AI-mediated decisions. For systems embedded in consequential work, evaluation should extend beyond acceptance metrics to discrepancy detection, appropriate overrides, verification behaviour, and sensitivity to erroneous recommendations. Neurophysiological measures are not required for routine deployment, but can validate design decisions, particularly where the question is whether an interface changes the organisation of cognition rather than the perceived effort (Dimoka et al., 2012; Riedl & Léger, 2016).

More broadly, retaining a human in an AI-assisted workflow is not equivalent to maintaining meaningful oversight. A confirmation action at the conclusion of an automated process can satisfy procedural responsibility while asking almost no substantive judgement of the user. In contexts where accountability remains with humans, including procurement, financial authorisation, and compliance, interface design must preserve a cognitively meaningful opportunity for evaluation before an action is finalised. The practical contribution of intentional friction is therefore not to complicate AI usability but to keep efficiency from eliminating the moment at which human judgement still applies.

## 5.7 Limitations and future work

Several considerations constrain the generalisability of these findings. First, the AI modality groups were relatively small and unequal with approximately 9-11 participants per condition for the EEG and perceptual analyses. The sample was further reduced for pupillometry and completion time measures due to signal loss and missing data. Consequently, the study had limited statistical power. Large effects that did not reach statistical significance should be interpreted as preliminary, while non-significant findings should not be taken as evidence that the modalities are equivalent. Larger and more balanced studies would be necessary in future work to assess the robustness and reproducibility of the multimethod patterns observed here.

Furthermore, the friction manipulations prioritised simplicity and experimental control. However, this study did not employ a direct manipulation check to establish whether participants experienced the intended differences in reconciliation, attentional distribution, or decision-relevant resistance. Subsequent research should assess these dimensions explicitly and examine friction structure independently from its overall magnitude. The interpretation concerning critical thinking is similarly inferential. Although the observed patterns are consistent with cognitive processes associated with executive control and deliberative reconciliation, this study did not directly assess reasoning quality or determine whether participants identified and challenged inaccurate AI-generated information. Future research could address this limitation by introducing consequential but detectable errors and measuring participants’ ability to detect discrepancies, override AI recommendations, and evaluate the quality of reasoning.

Several methodological considerations also limit the findings. Differences in interface layout and information density across modalities may have contributed to the observed pupillometric and neurophysiological responses independent of the experimental manipulations. In addition, participants’ initial exposure to generative AI interfaces may have introduced novelty-related arousal. Future studies should therefore incorporate greater photometric control and examine responses following repeated exposure. Additionally, comparisons involving the manual condition should be interpreted with caution as MiC differed from the AI conditions in its availability of assistance and in its interaction structure. Moreover, the use of a single, brief enterprise task limits the extent to which these findings can be generalised to prolonged use, more complex workflows, or higher-stakes decision making environments.

Finally, laboratory evidence should be extended into deployed organisational settings. The GENAIA environment was developed with an industrial partner to reproduce realistic enterprise workflows, but the consequences of intentional friction may change with repeated use and growing familiarity. Longitudinal and field studies would therefore provide an important test of whether synthesis-based reconciliation continues to preserve meaningful human engagement once AI-mediated work becomes routine.

## Funding and Acknowledgements

This research was supported by NSERC Alliance Grant (ALLRP 575332-22, Léger).

We gratefully acknowledge the contributions of our student research assistant, Pauline Malaguti, for her dedicated assistance with data collection for this study.

The authors report generative AI was not used in their research or preparation of this manuscript.

# Appendix A

## Measurement Instruments, Scale Items, and Reliability

| Construct | Scale | Items / Tool | Items | $\alpha$ | Reference |
|---|---|---|---|---|---|
| **Perceived usefulness** | 1–7 | • Using this system in my job would enable me to accomplish tasks more quickly.<br>• Using this system would improve my job performance.<br>• Using this system in my job would increase my productivity.<br>• Using this system would enhance my effectiveness on the job.<br>• Using this system would make it easier to do my job. | 5 | .93 | Davis (1989) |
| **Confidence** | 1–7 | I am convinced of the output given to me by the system. | 1 | — | Falconnet et al. (2023) |
| **Trust** | 1–7 | The system can be trusted. | 1 | — | Falconnet et al. (2023) |
| **Sense of agency** | 1–100 | How much in control were you during this task? | 1 | — | Metcalfe & Greene (2007) |
| **Cognitive load (self-report)** | 0–100 | • How mentally demanding was the task?<br>• How physically demanding was the task?<br>• How hurried or rushed was the pace of the task?<br>• How successful were you in accomplishing what you were asked to do?<br>• How hard did you have to work to accomplish your level of performance?<br>• How insecure, discouraged, irritated, stressed, and annoyed were you? | 6 | .86 | Hart & Staveland (1988) |
| **Cognitive load (physiological)** | mm | Mean pupil dilation recorded via Eye Tracker Tobii Pro Lab (Tobii AB, Stockholm, Sweden). | — | — | Beatty (1982) |
| | $\mu V^2/Hz$ | Frontal theta activity recorded via continuous EEG using 32-channel BrainVision system | — | — | Cavanagh & Frank (2014), Sauseng et al., (2010) |
| **Task completion time** | seconds | Time elapsed from task onset to task completion, recorded automatically by the system. | — | — | — |

# Appendix B

## Regions of Interest for EEG Analysis

**Table B1.**

*Band-power ROIs, scalp channels, and approximate Brodmann areas*

| ROI | Channels | Approximate Brodmann areas |
| --- | --- | --- |
| Frontal midline | Fp1, Fp2, Fz | BA 8, 9, 10 |
| Frontal left | F7, F3 | BA 9, 44, 45, 46 |
| Frontal right | F8, F4 | BA 9, 44, 45, 46 |
| Frontocentral left | FC5, FC1 | BA 4, 6, 44 |
| Frontocentral right | FC2, FC6 | BA 4, 6, 44 |
| Central left | C3 | BA 1, 2, 3, 4 |
| Central midline | Cz | BA 1, 2, 3, 4, 6 |
| Central right | C4 | BA 1, 2, 3, 4 |
| Centroparietal left | CP5, CP1 | BA 5, 7, 40 |
| Centroparietal right | CP2, CP6 | BA 5, 7, 40 |
| Parietal left | P7, P3 | BA 7, 39, 40 |
| Parietal midline | Pz | BA 7 |
| Parietal right | P8, P4 | BA 7, 39, 40 |
| Temporal left | T7, TP9 | BA 21, 22, 37 |
| Temporal right | T8, TP10 | BA 21, 22, 37 |
| Parieto-occipital | PO9, PO10 | BA 18, 19 |
| Occipital | O1, Oz, O2 | BA 17, 18 |

*Note. These 17 ROIs form a non-overlapping partition of the 32-channel 10–20 montage used. Brodmann labels are approximate craniocortical correspondences, not individualised projections (Okamoto et al., 2004).*

**Figure B1.**

*EEG Montage with corresponding regions of interest*

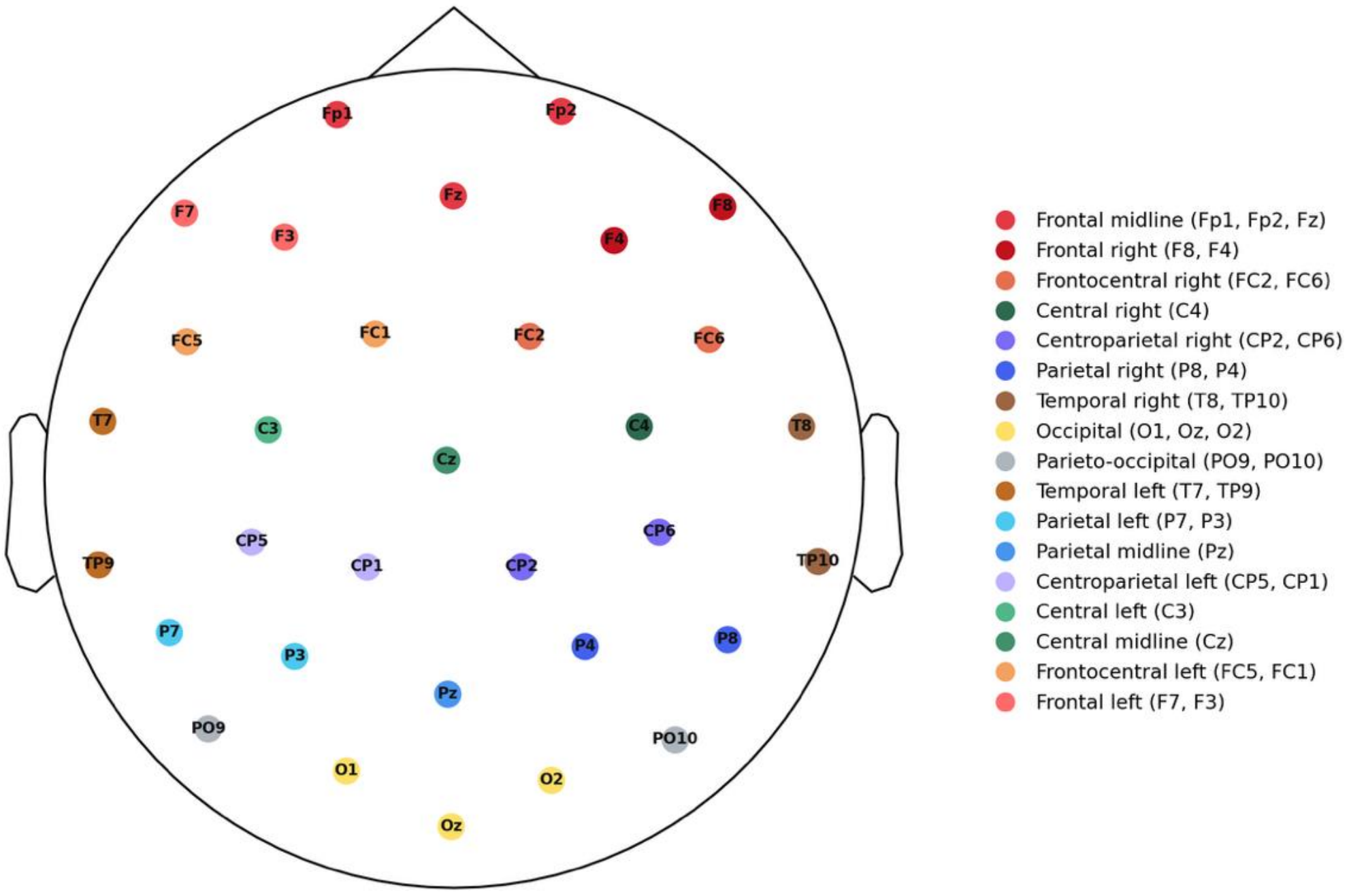

# Appendix C

## Results of Planned Contrasts and Pairwise Comparisons H1-H7

**Table C1.**

*Planned orthogonal contrasts by DV*

| DV | Contrast | estimate | SE | $t$ | $p$ | $d$ |
|---|---|---|---|---|---|---|
| **Perceived Usefulness** | MiC vs Mi1 + Mi2 + Mi3 | 16.84 | 11.7 | 1.44 | .160 | 0.55 |
| | Mi1 vs Mi2 + Mi3 | -7.74 | 13.9 | -0.56 | .578 | -0.15 |
| **Confidence** | **MiC vs Mi1 + Mi2 + Mi3** | **27.52** | **11.5** | **2.39** | **.024** | **0.90** |
| | Mi1 vs Mi2 + Mi3 | 0.99 | 13.3 | 0.07 | .941 | 0.02 |
| **Trust** | **MiC vs Mi1 + Mi2 + Mi3** | **30.14** | **9.75** | **3.09** | **.005** | **1.18** |
| | Mi1 vs Mi2 + Mi3 | -0.33 | 12.2 | -0.03 | .979 | -0.01 |
| **Sense of Agency** | MiC vs Mi1 + Mi2 + Mi3 | -5.99 | 12.3 | -0.49 | .631 | -0.18 |
| | Mi1 vs Mi2 + Mi3 | -6.12 | 14.3 | -0.43 | .671 | -0.12 |
| **NASA-TLX** | **MiC vs Mi1 + Mi2 + Mi3** | **-20.45** | **8.81** | **-2.32** | **.028** | **-0.89** |
| | Mi1 vs Mi2 + Mi3 | 6.13 | 11.4 | 0.54 | .595 | 0.17 |
| **Pupil Diameter** | **MiC vs Mi1 + Mi2 + Mi3** | **23.49** | **6.04** | **3.89** | **.001** | **1.75** |
| | Mi1 vs Mi2 + Mi3 | -3.67 | 8.21 | -0.45 | .659 | -0.18 |
| **Completion Time (LMM)** | **MiC vs Mi1 + Mi2 + Mi3** | **124** | **40.8** | **3.04** | **.005** | **1.20** |
| | Mi1 vs Mi2 + Mi3 | -74.3 | 48.7 | -1.53 | .134 | -0.44 |

**Table C2.**

*Pairwise post hoc comparisons by DV (Tukey adjusted)*

| DV | Contrast | estimate | SE | $t$ | $p$ *adj.* | $d$ |
|---|---|---|---|---|---|---|
| **Perceived Usefulness** | MiC vs Mi1 | -8.19 | 6.23 | -1.32 | .559 | -0.41 |
| | MiC vs Mi2 | -12.47 | 5.76 | -2.16 | .150 | -0.67 |
| | MiC vs Mi3 | 3.83 | 5.76 | 0.67 | .910 | 0.21 |
| | Mi1 vs Mi2 | -4.28 | 7.87 | -0.54 | .948 | -0.15 |
| | Mi1 vs Mi3 | 12.03 | 7.87 | 1.53 | .428 | 0.42 |
| | Mi2 vs Mi3 | 16.31 | 7.47 | 2.18 | .141 | 0.60 |
| **Confidence** | MiC vs Mi1 | -8.84 | 6.07 | -1.46 | .471 | -0.45 |
| | MiC vs Mi2 | -11.35 | 5.61 | -2.03 | .195 | -0.62 |
| | MiC vs Mi3 | -7.32 | 5.61 | -1.31 | .564 | -0.40 |
| | Mi1 vs Mi2 | -2.51 | 7.57 | -0.33 | .987 | -0.09 |
| | Mi1 vs Mi3 | 1.52 | 7.57 | 0.20 | .997 | 0.05 |
| | Mi2 vs Mi3 | 4.03 | 7.18 | 0.56 | .943 | 0.15 |
| **Trust** | MiC vs Mi1 | -10.16 | 5.36 3 | -1.89 | .248 | -0.61 |
| | **MiC vs Mi2** | **-15.03** | **4.98** | **-3.02** | **.022** | **-0.96** |
| | MiC vs Mi3 | -4.95 | 4.98 | -1.00 | .753 | -0.32 |
| | Mi1 vs Mi2 | -4.87 | 6.93 | -0.70 | .895 | -0.20 |
| | Mi1 vs Mi3 | 5.2 | 6.93 | 0.75 | .876 | 0.22 |
| | Mi2 vs Mi3 | 10.08 | 6.6 | 1.53 | .430 | 0.44 |
| **Sense of Agency** | MiC vs Mi1 | -0.0433 | 6.51 | -0.01 | 1.000 | 0.00 |
| | MiC vs Mi2 | 1.1252 | 6.01 | 0.19 | .998 | 0.06 |
| | MiC vs Mi3 | 4.9114 | 6.01 | 0.82 | .846 | 0.25 |
| | Mi1 vs Mi2 | 1.1685 | 8.14 | 0.14 | .999 | 0.04 |
| | Mi1 vs Mi3 | 4.9546 | 8.14 | 0.61 | .929 | 0.17 |
| | Mi2 vs Mi3 | 3.7861 | 7.72 | 0.49 | .961 | 0.13 |
| **NASA-TLX** | MiC vs Mi1 | 8.86 | 4.95 | 1.79 | .295 | 0.60 |
| | **MiC vs Mi2** | **14.53** | **4.61** | **3.15** | **.016** | **1.04** |
| | MiC vs Mi3 | -2.94 | 4.61 | -0.64 | .919 | -0.21 |
| | Mi1 vs Mi2 | 5.67 | 6.51 | 0.87 | .820 | 0.27 |
| | Mi1 vs Mi3 | -11.8 | 6.51 | -1.81 | .282 | -0.56 |
| | **Mi2 vs Mi3** | **-17.48** | **6.23** | **-2.81** | **.036** | **-0.85** |

| DV | Contrast | estimate | SE | $t$ | $p$ *adj.* | $d$ |
| --- | --- | --- | --- | --- | --- | --- |
| **Pupil Diameter** | MiC vs Mi1 | -9.05 | 3.46 | -2.62 | .069 | -1.09 |
| | **MiC vs Mi2** | **-12.91** | **3.20** | **-4.04** | **.003** | **-1.65** |
| | MiC vs Mi3 | -1.53 | 3.40 | -0.45 | .969 | -0.18 |
| | Mi1 vs Mi2 | -3.85 | 4.62 | -0.83 | .838 | -0.33 |
| | Mi1 vs Mi3 | 7.52 | 4.76 | 1.58 | .407 | 0.62 |
| | Mi2 vs Mi3 | 11.38 | 4.55 | 2.50 | .083 | 0.96 |
| **Completion Time (LMM)** | **MiC vs Mi1** | **-66.1** | **21.8** | **-3.04** | **.022** | **-0.99** |
| | MiC vs Mi2 | -12.4 | 19.8 | -0.63 | .923 | -0.20 |
| | MiC vs Mi3 | -45.5 | 20.8 | -2.19 | .144 | -0.70 |
| | Mi1 vs Mi2 | 53.7 | 27.3 | 1.97 | .215 | 0.57 |
| | Mi1 vs Mi3 | 20.6 | 28 | 0.73 | .883 | 0.21 |
| | Mi2 vs Mi3 | -33.1 | 26.3 | -1.26 | .594 | -0.36 |

# Appendix D

## Summary of Hypothesis Tests

| **Hypothesis** | | **Direction** | **Supported** |
|---|---|---|---|
| H1a | Users will perceive an AI-assisted information system as more useful than a non-AI-assisted system when performing utilitarian tasks. | | No |
| H1b | Friction-augmented AI modalities (Mi2 and Mi3) will be perceived as more useful than a frictionless chatbot. | Opposite | No |
| H1c | The synthesis-based modality will be perceived as more useful than the distribution-based modality. | | No |
| H2a | Users will report higher confidence in an AI-assisted system than in a non-AI-assisted system when performing utilitarian tasks. | | Yes |
| H2b | Friction-augmented AI modalities will engender higher confidence than a frictionless chatbot. | | No |
| H2c | The synthesis-based modality will engender higher confidence than the distributed-based modality. | | No |
| H3a | Users will report higher trust in an AI-assisted system than in a non-AI-assisted system when performing utilitarian tasks | | Yes |
| H3b | Friction-augmented AI modalities will produce higher user trust than a frictionless chatbot. | Opposite | No |
| H3c | The synthesis-based modality will produce higher trust than the distribution-based modality. | | No |
| H4a | Users will report a higher sense of agency in a manual control condition than in AI-assisted conditions. | | No |
| H4b | Friction-augmented AI modalities will produce a higher sense of agency than a frictionless chatbot. | Opposite | No |
| H4c | The synthesis-based modality will produce a higher sense of agency than the distribution-based modality. | | No |
| H5a | Users will complete utilitarian tasks faster with AI assistance than without. | Opposite* | No |
| H5b | Friction-augmented AI modalities will require longer task completion times than a frictionless chatbot. | Opposite | No |
| H5c | The distribution-based modality will require longer completion times than the synthesis-based modality. | | No |
| H6a | The mode of AI interaction will significantly influence perceived cognitive load, as reflected in self-reported workload. | | Yes |
| H6b | Friction-augmented AI modalities will produce higher perceived cognitive load than a frictionless chatbot. | | No |
| H6c | Perceived cognitive load will be higher under the distributed-based modality than under the synthesis-based modality. | | Yes |
| H7a | Experienced cognitive load, indexed by the task-evoked pupillary response, will be lower under AI assistance than under manual completion. | Opposite* | No |
| H7b | Experienced cognitive load will be greater under friction-augmented modalities than under a frictionless chatbot. | | No |

| | | |
| --- | --- | --- |
| H7c | The task-evoked pupillary response will be smaller under the distribution-based modality than under the synthesis-based modality, diverging from perceived load. | No |

*Note.* * significant

# Appendix E

## Results of Planned Contrasts H7

### Table E1.

*Omnibus results by ROI*

| ROI | band | $F$ | $\eta p^2$ | $p$ |
| --- | --- | --- | --- | --- |
| Frontal midline | theta | 2.15 | 0.2267 | 0.122828 |
| | alpha | 12.308 | 0.6266 | 6.16E-05 |
| | beta | 3.985 | 0.3521 | 0.020786 |
| Frontal right | theta | 0.579 | 0.0731 | 0.635161 |
| | alpha | 0.707 | 0.0879 | 0.558071 |
| | beta | 4.276 | 0.3683 | 0.016008 |
| Frontocentral right | theta | 2.025 | 0.2164 | 0.13974 |
| | alpha | 3.175 | 0.3021 | 0.044292 |
| | beta | 13.278 | 0.6442 | 3.67E-05 |
| Central right | theta | 0.92 | 0.1115 | 0.44738 |
| | alpha | 2.433 | 0.2491 | 0.092029 |
| | beta | 6.073 | 0.453 | 0.003579 |
| Centroparietal right | theta | 3.211 | 0.3045 | 0.042786 |
| | alpha | 8.075 | 0.5241 | 0.000824 |
| | beta | 2.614 | 0.2628 | 0.076758 |
| Parietal right | theta | 1.51 | 0.1707 | 0.239717 |
| | alpha | 15.921 | 0.6846 | 1E-05 |
| | beta | 0.916 | 0.111 | 0.449351 |
| Temporal right | theta | 0.821 | 0.1007 | 0.495984 |
| | alpha | 2.733 | 0.2715 | 0.068155 |
| | beta | 0.405 | 0.0523 | 0.750988 |
| Occipital | theta | 1.831 | 0.1998 | 0.170988 |
| | alpha | 29.365 | 0.8002 | 7.09E-08 |
| | beta | 47.612 | 0.8665 | 8.67E-10 |
| Parieto Occipital | theta | 2.475 | 0.2524 | 0.088185 |
| | alpha | 12.359 | 0.6276 | 6E-05 |
| | beta | 0.58 | 0.0733 | 0.634043 |
| Temporal left | theta | 0.264 | 0.0348 | 0.850563 |
| | alpha | 2.085 | 0.2214 | 0.131366 |
| | beta | 0.646 | 0.081 | 0.593612 |
| Parietal left | theta | 1.102 | 0.1306 | 0.3695 |
| | alpha | 3.073 | 0.2953 | 0.048847 |
| | beta | 0.791 | 0.0974 | 0.511742 |
| Parietal midline | theta | 1.595 | 0.1786 | 0.21915 |
| | alpha | 2.795 | 0.2759 | 0.064132 |
| | beta | 3.927 | 0.3488 | 0.021906 |
| Centroparietal left | theta | 2.817 | 0.2775 | 0.062736 |
| | alpha | 70.57 | 0.9059 | 1.9E-11 |
| | beta | 9.879 | 0.5739 | 0.000254 |
| Central left | theta | 1.081 | 0.1284 | 0.377872 |
| | alpha | 6.502 | 0.47 | 0.002572 |
| | beta | 2.281 | 0.2373 | 0.107382 |
| Central midline | theta | 9.474 | 0.5637 | 0.000327 |
| | alpha | 4.447 | 0.3775 | 0.013769 |
| | beta | 1.958 | 0.1251 | 0.274023 |

## Table E2.

*Planned orthogonal contrasts by ROI: MIC vs MI1+MI2+MI3*

| ROI | band | estimate | *SE* | *t* | *p* | *d* |
|---|---|---|---|---|---|---|
| Frontal midline | theta | -6.08974 | 10.74456 | -0.56677 | 0.576605 | -0.24167 |
| | alpha | -4.24423 | 8.759486 | -0.48453 | 0.632799 | -0.2066 |
| | beta | -3.02286 | 9.217692 | -0.32794 | 0.746057 | -0.13983 |
| Frontal right | theta | 7.015385 | 11.68802 | 0.60022 | 0.554493 | 0.255935 |
| | alpha | 3.549145 | 8.299278 | 0.427645 | 0.673066 | 0.182348 |
| | beta | -3.53718 | 7.395578 | -0.47828 | 0.637167 | -0.20394 |
| Frontocentral right | theta | 8.886111 | 6.681906 | 1.329877 | 0.197183 | 0.567061 |
| | alpha | 0.935684 | 6.593077 | 0.141919 | 0.888436 | 0.060515 |
| | beta | -5.7688 | 5.603228 | -1.02955 | 0.314408 | -0.439 |
| Central right | theta | -0.63611 | 8.321532 | -0.07644 | 0.939759 | -0.03259 |
| | alpha | 2.036111 | 7.225143 | 0.281809 | 0.780724 | 0.120164 |
| | beta | -3.29679 | 6.518639 | -0.50575 | 0.618063 | -0.21565 |
| Centroparietal right | theta | -14.2979 | 7.347191 | -1.94603 | 0.064536 | -0.82979 |
| | alpha | -3.78761 | 5.715116 | -0.66273 | 0.514384 | -0.28259 |
| | beta | -2.93568 | 6.338949 | -0.46312 | 0.647828 | -0.19747 |
| Parietal right | theta | -9.04017 | 7.054282 | -1.28152 | 0.213356 | -0.54644 |
| | alpha | -0.70855 | 5.934466 | -0.1194 | 0.906046 | -0.05091 |
| | beta | 1.53141 | 6.315109 | 0.242499 | 0.81064 | 0.103402 |
| Temporal right | theta | -5.71197 | 9.746588 | -0.58605 | 0.563808 | -0.24989 |
| | alpha | 5.013889 | 6.702977 | 0.748009 | 0.462376 | 0.318952 |
| | beta | -1.4547 | 8.568294 | -0.16978 | 0.866737 | -0.07239 |
| Occipital | theta | -14.6175 | 9.213848 | -1.58647 | 0.126902 | -0.67647 |
| | alpha | -1.23312 | 6.743234 | -0.18287 | 0.856577 | -0.07798 |
| | beta | 6.914957 | 4.797535 | 1.441356 | 0.163568 | 0.614596 |
| Parieto Occipital | theta | -15.8778 | 10.57124 | -1.50198 | 0.147321 | -0.64045 |
| | alpha | -10.1818 | 9.493494 | -1.07251 | 0.295117 | -0.45732 |
| | beta | -5.67885 | 8.470393 | -0.67043 | 0.509558 | -0.28587 |
| Temporal left | theta | 6.52265 | 9.469507 | 0.688806 | 0.498146 | 0.293708 |
| | alpha | 5.372436 | 7.890942 | 0.680836 | 0.503079 | 0.290309 |
| | beta | -9.61816 | 9.533549 | -1.00888 | 0.324003 | -0.43019 |
| Parietal left | theta | -4.91453 | 7.474208 | -0.65753 | 0.51766 | -0.28037 |
| | alpha | 5.822436 | 6.164574 | 0.944499 | 0.355173 | 0.402736 |
| | beta | -1.35897 | 6.798423 | -0.1999 | 0.843398 | -0.08524 |
| Parietal midline | theta | -5.86774 | 7.175537 | -0.81774 | 0.422273 | -0.34869 |
| | alpha | -2.31795 | 6.393615 | -0.36254 | 0.720407 | -0.15459 |
| | beta | -3.29979 | 4.027157 | -0.81938 | 0.421356 | -0.34939 |
| Centroparietal left | theta | 2.251496 | 5.403955 | 0.416638 | 0.68098 | 0.177655 |
| | alpha | 2.69188 | 5.354465 | 0.502736 | 0.620146 | 0.214367 |
| | beta | -4.64466 | 6.683942 | -0.6949 | 0.494394 | -0.29631 |
| Central left | theta | -12.8118 | 7.263108 | -1.76395 | 0.091624 | -0.75215 |
| | alpha | -5.06197 | 6.822316 | -0.74197 | 0.465953 | -0.31638 |
| | beta | -7.15299 | 6.857068 | -1.04316 | 0.308204 | -0.4448 |
| Central midline | theta | -9.30278 | 5.462699 | -1.70296 | 0.102663 | -0.72615 |
| | alpha | -6.79188 | 5.226137 | -1.2996 | 0.207192 | -0.55415 |
| | beta | -12.6748 | 4.457112 | -2.84372 | 0.009447 | -1.21257 |
| Frontocentral left | theta | -16.7897 | 7.212284 | -2.32794 | 0.029509 | -0.99264 |
| | alpha | -9.17756 | 6.773635 | -1.35489 | 0.189202 | -0.57773 |
| | beta | -9.14124 | 6.162915 | -1.48327 | 0.152189 | -0.63247 |
| Frontal left | theta | -5.70705 | 11.25221 | -0.50719 | 0.617065 | -0.21627 |
| | alpha | -3.82372 | 9.54501 | -0.4006 | 0.692579 | -0.17082 |
| | beta | -9.04957 | 8.316964 | -1.08809 | 0.288334 | -0.46396 |

**Table E3.**

*Planned orthogonal contrasts by ROI: MI1 vs MI2+MI3*

| ROI | band | *estimate* | *SE* | *t* | *p* | *d* |
|---|---|---|---|---|---|---|
| Frontal midline | theta | 13.33 | 10.64 | 1.253 | 0.223 | 0.534 |
| | alpha | 21.03 | 8.68 | 2.423 | 0.024 | 1.033 |
| | beta | -6.66 | 9.13 | -0.73 | 0.473 | -0.311 |
| Frontal right | theta | 3.9 | 11.58 | 0.337 | 0.739 | 0.144 |
| | alpha | 6.81 | 8.22 | 0.828 | 0.417 | 0.353 |
| | beta | -7.38 | 7.33 | -1.008 | 0.324 | -0.43 |
| Frontocentral right | theta | -13.95 | 6.62 | -2.107 | 0.047 | -0.899 |
| | alpha | 2.23 | 6.53 | 0.342 | 0.736 | 0.146 |
| | beta | -9.13 | 5.55 | -1.645 | 0.114 | -0.701 |
| Central right | theta | -9.3 | 8.24 | -1.129 | 0.271 | -0.481 |
| | alpha | 9.2 | 7.16 | 1.286 | 0.212 | 0.548 |
| | beta | -7.26 | 6.46 | -1.124 | 0.273 | -0.479 |
| Centroparietal right | theta | -2.94 | 7.28 | -0.404 | 0.69 | -0.172 |
| | alpha | 16.49 | 5.66 | 2.914 | 0.008 | 1.242 |
| | beta | 4.77 | 6.28 | 0.76 | 0.456 | 0.324 |
| Parietal right | theta | 9.01 | 6.99 | 1.29 | 0.211 | 0.55 |
| | alpha | 22.86 | 5.88 | 3.888 | 0.001 | 1.658 |
| | beta | 8.61 | 6.26 | 1.376 | 0.183 | 0.587 |
| Temporal right | theta | -0.62 | 9.65 | -0.064 | 0.949 | -0.027 |
| | alpha | 8.35 | 6.64 | 1.257 | 0.222 | 0.536 |
| | beta | 7.46 | 8.49 | 0.878 | 0.389 | 0.375 |
| Occipital | theta | 2.64 | 9.13 | 0.289 | 0.775 | 0.123 |
| | alpha | 13.2 | 6.68 | 1.977 | 0.061 | 0.843 |
| | beta | 5.43 | 4.75 | 1.142 | 0.266 | 0.487 |
| Parieto Occipital | theta | 11.96 | 10.47 | 1.142 | 0.266 | 0.487 |
| | alpha | 24.87 | 9.4 | 2.645 | 0.015 | 1.128 |
| | beta | 5.98 | 8.39 | 0.712 | 0.484 | 0.304 |
| Temporal left | theta | -3.27 | 9.38 | -0.349 | 0.731 | -0.149 |
| | alpha | 6.14 | 7.82 | 0.786 | 0.44 | 0.335 |
| | beta | 3.33 | 9.44 | 0.353 | 0.728 | 0.15 |
| Parietal left | theta | -8.06 | 7.4 | -1.088 | 0.288 | -0.464 |
| | alpha | 12.59 | 6.11 | 2.062 | 0.051 | 0.879 |
| | beta | 10.33 | 6.73 | 1.534 | 0.139 | 0.654 |
| Parietal midline | theta | -9.55 | 7.11 | -1.343 | 0.193 | -0.573 |
| | alpha | 15.07 | 6.33 | 2.379 | 0.026 | 1.014 |
| | beta | -0.36 | 3.99 | -0.091 | 0.928 | -0.039 |
| Centroparietal left | theta | -2.7 | 5.35 | -0.504 | 0.619 | -0.215 |
| | alpha | 21.63 | 5.3 | 4.078 | >0.001 | 1.739 |
| | beta | 11.75 | 6.62 | 1.775 | 0.09 | 0.757 |
| Central left | theta | 1.21 | 7.19 | 0.169 | 0.868 | 0.072 |
| | alpha | 21.03 | 6.76 | 3.112 | 0.005 | 1.327 |
| | beta | -9.26 | 6.79 | -1.363 | 0.187 | -0.581 |
| Central midline | theta | -17.47 | 5.41 | -3.228 | 0.004 | -1.377 |
| | alpha | 11.77 | 5.18 | 2.274 | 0.033 | 0.97 |
| | beta | -2.24 | 4.42 | -0.507 | 0.617 | -0.216 |
| Frontocentral left | theta | 5.63 | 7.14 | 0.789 | 0.439 | 0.336 |
| | alpha | 14.09 | 6.71 | 2.1 | 0.047 | 0.896 |
| | beta | -2.77 | 6.1 | -0.454 | 0.655 | -0.193 |
| Frontal left | theta | 2.41 | 11.15 | 0.216 | 0.831 | 0.092 |
| | alpha | 10.79 | 9.45 | 1.141 | 0.266 | 0.487 |
| | beta | -1.68 | 8.24 | -0.204 | 0.84 | -0.087 |

**Table E4.**

*Planned orthogonal contrasts by ROI**:** MI2 vs MI3*

| ROI | band | estimate | *SE* | $t$ | $p$ | $d$ |
| --- | --- | --- | --- | --- | --- | --- |
| Frontal midline | theta | 12.000 | 6.170 | 1.945 | 0.065 | 0.829 |
| | alpha | 15.775 | 5.030 | 3.136 | 0.005 | 1.337 |
| | beta | 14.975 | 5.293 | 2.829 | 0.010 | 1.206 |
| Frontal right | theta | -8.100 | 6.712 | -1.207 | 0.240 | -0.515 |
| | alpha | 4.750 | 4.766 | 0.997 | 0.330 | 0.425 |
| | beta | 11.450 | 4.247 | 2.696 | 0.013 | 1.150 |
| Frontocentral right | theta | -0.475 | 3.837 | -0.124 | 0.903 | -0.053 |
| | alpha | 9.925 | 3.786 | 2.621 | 0.016 | 1.118 |
| | beta | 11.150 | 3.218 | 3.465 | 0.002 | 1.478 |
| Central right | theta | 5.725 | 4.779 | 1.198 | 0.244 | 0.511 |
| | alpha | 8.175 | 4.149 | 1.970 | 0.062 | 0.840 |
| | beta | 11.325 | 3.743 | 3.025 | 0.006 | 1.290 |
| Centroparietal right | theta | 10.450 | 4.219 | 2.477 | 0.021 | 1.056 |
| | alpha | 5.550 | 3.282 | 1.691 | 0.105 | 0.721 |
| | beta | 8.075 | 3.640 | 2.218 | 0.037 | 0.946 |
| Parietal right | theta | 3.900 | 4.051 | 0.963 | 0.346 | 0.411 |
| | alpha | 2.300 | 3.408 | 0.675 | 0.507 | 0.288 |
| | beta | 2.525 | 3.627 | 0.696 | 0.494 | 0.297 |
| Temporal right | theta | 8.600 | 5.597 | 1.536 | 0.139 | 0.655 |
| | alpha | 7.875 | 3.849 | 2.046 | 0.053 | 0.872 |
| | beta | 2.900 | 4.920 | 0.589 | 0.562 | 0.251 |
| Occipital | theta | 9.250 | 5.291 | 1.748 | 0.094 | 0.745 |
| | alpha | 15.175 | 3.872 | 3.919 | 0.001 | 1.671 |
| | beta | 11.150 | 2.755 | 4.047 | 0.001 | 1.726 |
| Parieto Occipital | theta | 10.400 | 6.071 | 1.713 | 0.101 | 0.730 |
| | alpha | 14.175 | 5.452 | 2.600 | 0.016 | 1.109 |
| | beta | 4.225 | 4.864 | 0.869 | 0.394 | 0.370 |
| Temporal left | theta | 2.450 | 5.438 | 0.451 | 0.657 | 0.192 |
| | alpha | 8.725 | 4.532 | 1.925 | 0.067 | 0.821 |
| | beta | 5.025 | 5.475 | 0.918 | 0.369 | 0.391 |
| Parietal left | theta | 5.500 | 4.292 | 1.281 | 0.213 | 0.546 |
| | alpha | 4.675 | 3.540 | 1.321 | 0.200 | 0.563 |
| | beta | 0.021 | 3.904 | 0.041 | 1.000 | 0.001 |
| Parietal midline | theta | 5.925 | 4.121 | 1.438 | 0.165 | 0.613 |
| | alpha | -3.600 | 3.672 | -0.980 | 0.338 | -0.418 |
| | beta | 7.275 | 2.313 | 3.146 | 0.005 | 1.341 |
| Centroparietal left | theta | 8.275 | 3.103 | 2.667 | 0.014 | 1.137 |
| | alpha | 6.350 | 3.075 | 2.065 | 0.051 | 0.881 |
| | beta | 11.225 | 3.838 | 2.924 | 0.008 | 1.247 |
| Central left | theta | -2.925 | 4.171 | -0.701 | 0.490 | -0.299 |
| | alpha | 2.750 | 3.918 | 0.702 | 0.490 | 0.299 |
| | beta | 7.300 | 3.938 | 1.854 | 0.077 | 0.790 |
| Central midline | theta | 4.225 | 3.137 | 1.347 | 0.192 | 0.574 |
| | alpha | 4.050 | 3.001 | 1.349 | 0.191 | 0.575 |
| | beta | 12.150 | 2.560 | 4.747 | 0.000 | 2.024 |
| Frontocentral left | theta | 2.300 | 4.142 | 0.555 | 0.584 | 0.237 |
| | alpha | 7.175 | 3.890 | 1.845 | 0.079 | 0.787 |
| | beta | 10.925 | 3.539 | 3.087 | 0.005 | 1.316 |
| Frontal left | theta | -3.675 | 6.462 | -0.569 | 0.575 | -0.243 |
| | alpha | 5.875 | 5.481 | 1.072 | 0.295 | 0.457 |
| | beta | 10.100 | 4.776 | 2.115 | 0.046 | 0.902 |

# Appendix F

## Results of Pairwise Comparisons by ROI

Pairwise contrasts between Mi1 and Mi2 are reported in Table E1. Contrasts significant at $p < .01$ were obtained for alpha at the left centroparietal, $b = -13.99$, $SE = 2.98$, $t(22) = -4.70$, $p < .001$, $d = -2.00$; alpha at the right parietal, $b = -12.58$, $SE = 3.30$, $t(22) = -3.81$, $p < .001$, $d = -1.62$; alpha at the frontal midline, $b = -18.40$, $SE = 4.87$, $t(22) = -3.78$, $p = .001$, $d = -1.61$; alpha at the occipital, $b = -14.19$, $SE = 3.75$, $t(22) = -3.78$, $p = .001$, $d = -1.61$; alpha at the parieto-occipital, $b = -19.52$, $SE = 5.28$, $t(22) = -3.70$, $p = .001$, $d = -1.58$; alpha at the right centroparietal, $b = -11.02$, $SE = 3.18$, $t(22) = -3.47$, $p = .002$, $d = -1.48$; alpha at the left central, $b = -11.89$, $SE = 3.79$, $t(22) = -3.13$, $p = .005$, $d = -1.34$; alpha at the left frontocentral, $b = -10.63$, $SE = 3.77$, $t(22) = -2.82$, $p = .010$, $d = -1.20$; beta at the occipital, $b = -8.29$, $SE = 2.67$, $t(22) = -3.11$, $p = .005$, $d = -1.32$; and beta at the left centroparietal, $b = -11.49$, $SE = 3.72$, $t(22) = -3.09$, $p = .005$, $d = -1.32$. Further contrasts significant at $p < .05$ and associated with large effect sizes were obtained for alpha at the central midline, $b = -7.91$, $SE = 2.91$, $t(22) = -2.72$, $p = .012$, $d = -1.16$; alpha at the left parietal, $b = -8.63$, $SE = 3.43$, $t(22) = -2.52$, $p = .020$, $d = -1.07$; alpha at the right temporal, $b = -8.11$, $SE = 3.73$, $t(22) = -2.18$, $p = .041$, $d = -0.93$; alpha at the right central, $b = -8.69$, $SE = 4.02$, $t(22) = -2.16$, $p = .042$, $d = -0.92$; theta at frontal $b = -12.67$, $SE = 5.98$, $t(22) = -2.12$, $p = .046$, $d = -0.90$; theta at the central midline, $b = 6.62$, $SE = 3.04$, $t(22) = 2.18$, $p = .040$, $d = 0.93$; and theta at the frontal midline, $b = -12.67$, $SE = 5.98$, $t(22) = -2.12$, $p = .046$, $d = -0.90$.

**Table F1.**
*Pairwise comparison by ROI: MI1 vs MI2*

| ROI | band | estimate | $SE$ | $t$ | $p$ | $d$ |
| --- | --- | --- | --- | --- | --- | --- |
| Frontal midline | theta | -12.667 | 5.977 | -2.119 | 0.046 | -0.904 |
| | alpha | -18.400 | 4.873 | -3.776 | 0.001 | -1.610 |
| | beta | -4.156 | 5.127 | -0.810 | 0.426 | -0.346 |
| Frontal right | theta | 2.100 | 6.502 | 0.323 | 0.750 | 0.138 |
| | alpha | -5.778 | 4.617 | -1.252 | 0.224 | -0.534 |
| | beta | -2.033 | 4.114 | -0.494 | 0.626 | -0.211 |
| Frontocentral right | theta | 7.211 | 3.717 | 1.940 | 0.065 | 0.827 |
| | alpha | -6.078 | 3.667 | -1.657 | 0.112 | -0.707 |
| | beta | -1.011 | 3.117 | -0.324 | 0.749 | -0.138 |
| Central right | theta | 1.789 | 4.629 | 0.386 | 0.703 | 0.165 |
| | alpha | -8.689 | 4.019 | -2.162 | 0.042 | -0.922 |
| | beta | -2.033 | 3.626 | -0.561 | 0.581 | -0.239 |
| Centroparietal right | theta | -3.756 | 4.087 | -0.919 | 0.368 | -0.392 |
| | alpha | -11.022 | 3.179 | -3.467 | 0.002 | -1.478 |
| | beta | -6.422 | 3.526 | -1.821 | 0.082 | -0.777 |
| Parietal right | theta | -6.456 | 3.924 | -1.645 | 0.114 | -0.701 |
| | alpha | -12.578 | 3.301 | -3.810 | 0.001 | -1.625 |
| | beta | -5.567 | 3.513 | -1.585 | 0.127 | -0.676 |
| Temporal right | theta | -3.989 | 5.422 | -0.736 | 0.470 | -0.314 |
| | alpha | -8.111 | 3.729 | -2.175 | 0.041 | -0.928 |
| | beta | -5.178 | 4.766 | -1.086 | 0.289 | -0.463 |
| Occipital | theta | -5.944 | 5.125 | -1.160 | 0.259 | -0.495 |
| | alpha | -14.189 | 3.751 | -3.783 | 0.001 | -1.613 |
| | beta | -8.289 | 2.669 | -3.106 | 0.005 | -1.324 |
| Parieto Occipital | theta | -11.178 | 5.880 | -1.901 | 0.071 | -0.811 |
| | alpha | -19.522 | 5.281 | -3.697 | 0.001 | -1.576 |
| | beta | -5.100 | 4.712 | -1.082 | 0.291 | -0.462 |
| Temporal left | theta | 0.411 | 5.268 | 0.078 | 0.938 | 0.033 |
| | alpha | -7.433 | 4.389 | -1.693 | 0.104 | -0.722 |
| | beta | -4.178 | 5.303 | -0.788 | 0.439 | -0.336 |
| Parietal left | theta | 1.278 | 4.158 | 0.307 | 0.761 | 0.131 |
| | alpha | -8.633 | 3.429 | -2.518 | 0.020 | -1.074 |
| | beta | -5.167 | 3.782 | -1.366 | 0.186 | -0.583 |
| Parietal midline | theta | 1.811 | 3.991 | 0.454 | 0.654 | 0.193 |
| | alpha | -5.733 | 3.557 | -1.612 | 0.121 | -0.687 |
| | beta | -3.456 | 2.240 | -1.543 | 0.137 | -0.658 |
| Centroparietal left | theta | -2.789 | 3.006 | -0.928 | 0.364 | -0.396 |
| | alpha | -13.989 | 2.978 | -4.697 | 0.000 | -2.003 |
| | beta | -11.489 | 3.718 | -3.090 | 0.005 | -1.318 |
| Central left | theta | 0.856 | 4.040 | 0.212 | 0.834 | 0.090 |
| | alpha | -11.889 | 3.795 | -3.133 | 0.005 | -1.336 |
| | beta | 0.978 | 3.814 | 0.256 | 0.800 | 0.109 |
| Central midline | theta | 6.622 | 3.039 | 2.179 | 0.040 | 0.929 |
| | alpha | -7.911 | 2.907 | -2.721 | 0.012 | -1.160 |
| | beta | -4.956 | 2.479 | -1.999 | 0.058 | -0.852 |
| Frontocentral left | theta | -3.967 | 4.012 | -0.989 | 0.334 | -0.422 |
| | alpha | -10.633 | 3.768 | -2.822 | 0.010 | -1.203 |
| | beta | -4.078 | 3.428 | -1.189 | 0.247 | -0.507 |
| Frontal left | theta | 0.633 | 6.259 | 0.101 | 0.920 | 0.043 |
| | alpha | -8.333 | 5.310 | -1.570 | 0.131 | -0.669 |
| | beta | -4.211 | 4.626 | -0.910 | 0.373 | -0.388 |

Pairwise contrasts between Mi1 and Mi3 are reported in Table E2. Contrasts significant at $p < .01$ were obtained for theta at the central midline, $b = 10.85$, $SE = 3.21$, $t(22) = 3.38$, $p = .003$, $d = 1.44$; beta at the right frontocentral, $b = 10.14$, $SE = 3.30$, $t(22) = 3.08$, $p = .006$, $d = 1.31$; and alpha at the right parietal, $b = -10.28$, $SE = 3.49$, $t(22) = -2.94$, $p = .008$, $d = -1.26$. Further contrasts significant at $p < .05$ and associated with large effect sizes were obtained for beta at the central midline, $b = 7.19$, $SE = 2.62$, $t(22) = 2.74$, $p = .012$, $d = 1.17$; beta at the right central, $b = 9.29$, $SE = 3.83$, $t(22) = 2.42$, $p = .024$, $d = 1.03$; beta at the right frontal, $b = 9.42$, $SE = 4.35$, $t(22) = 2.16$, $p = .042$, $d = 0.92$; alpha at the parietal midline, $b = -9.33$, $SE = 3.76$, $t(22) = -2.48$, $p = .021$, $d = -1.06$; alpha at the left centroparietal, $b = -7.64$, $SE = 3.15$, $t(22) = -2.43$, $p = .024$, $d = -1.03$; and alpha at the left central, $b = -9.14$, $SE = 4.01$, $t(22) = -2.28$, $p = .033$, $d = -0.97$.

**Table F2.**
*Pairwise comparison by ROI: MI1 vs MI3*

| ROI | band | estimate | $SE$ | $t$ | $p$ | $d$ |
|---|---|---|---|---|---|---|
| Frontal midline | theta | -0.667 | 6.321 | -0.105 | 0.917 | -0.045 |
| | alpha | -2.625 | 5.153 | -0.509 | 0.616 | -0.217 |
| | beta | 10.819 | 5.423 | 1.995 | 0.059 | 0.851 |
| Frontal right | theta | -6.000 | 6.876 | -0.873 | 0.392 | -0.372 |
| | alpha | -1.028 | 4.882 | -0.211 | 0.835 | -0.090 |
| | beta | 9.417 | 4.351 | 2.164 | 0.042 | 0.923 |
| Frontocentral right | theta | 6.736 | 3.931 | 1.714 | 0.101 | 0.731 |
| | alpha | 3.847 | 3.879 | 0.992 | 0.332 | 0.423 |
| | beta | 10.139 | 3.296 | 3.076 | 0.006 | 1.312 |
| Central right | theta | 7.514 | 4.895 | 1.535 | 0.139 | 0.654 |
| | alpha | -0.514 | 4.250 | -0.121 | 0.905 | -0.052 |
| | beta | 9.292 | 3.835 | 2.423 | 0.024 | 1.033 |
| Centroparietal right | theta | 6.694 | 4.322 | 1.549 | 0.136 | 0.660 |
| | alpha | -5.472 | 3.362 | -1.628 | 0.118 | -0.694 |
| | beta | 1.653 | 3.729 | 0.443 | 0.662 | 0.189 |
| Parietal right | theta | -2.556 | 4.150 | -0.616 | 0.544 | -0.263 |
| | alpha | -10.278 | 3.491 | -2.944 | 0.008 | -1.255 |
| | beta | -3.042 | 3.715 | -0.819 | 0.422 | -0.349 |
| Temporal right | theta | 4.611 | 5.734 | 0.804 | 0.430 | 0.343 |
| | alpha | -0.236 | 3.943 | -0.060 | 0.953 | -0.026 |
| | beta | -2.278 | 5.041 | -0.452 | 0.656 | -0.193 |
| Occipital | theta | 3.306 | 5.420 | 0.610 | 0.548 | 0.260 |
| | alpha | 0.986 | 3.967 | 0.249 | 0.806 | 0.106 |
| | beta | 2.861 | 2.822 | 1.014 | 0.322 | 0.432 |
| Parieto Occipital | theta | -0.778 | 6.219 | -0.125 | 0.902 | -0.053 |
| | alpha | -5.347 | 5.585 | -0.957 | 0.349 | -0.408 |
| | beta | -0.875 | 4.983 | -0.176 | 0.862 | -0.075 |
| Temporal left | theta | 2.861 | 5.571 | 0.514 | 0.613 | 0.219 |
| | alpha | 1.292 | 4.642 | 0.278 | 0.783 | 0.119 |
| | beta | 0.847 | 5.608 | 0.151 | 0.881 | 0.064 |
| Parietal left | theta | 6.778 | 4.397 | 1.541 | 0.137 | 0.657 |
| | alpha | -3.958 | 3.626 | -1.092 | 0.287 | -0.465 |
| | beta | -5.167 | 3.999 | -1.292 | 0.210 | -0.551 |
| Parietal midline | theta | 7.736 | 4.221 | 1.833 | 0.080 | 0.781 |
| | alpha | -9.333 | 3.761 | -2.481 | 0.021 | -1.058 |
| | beta | 3.819 | 2.369 | 1.612 | 0.121 | 0.687 |
| Centroparietal left | theta | 5.486 | 3.179 | 1.726 | 0.098 | 0.736 |
| | alpha | -7.639 | 3.150 | -2.425 | 0.024 | -1.034 |
| | beta | -0.264 | 3.932 | -0.067 | 0.947 | -0.029 |
| Central left | theta | -2.069 | 4.273 | -0.484 | 0.633 | -0.207 |
| | alpha | -9.139 | 4.013 | -2.277 | 0.033 | -0.971 |
| | beta | 8.278 | 4.034 | 2.052 | 0.052 | 0.875 |
| Central midline | theta | 10.847 | 3.214 | 3.375 | 0.003 | 1.439 |
| | alpha | -3.861 | 3.074 | -1.256 | 0.222 | -0.536 |
| | beta | 7.194 | 2.622 | 2.744 | 0.012 | 1.170 |
| Frontocentral left | theta | -1.667 | 4.243 | -0.393 | 0.698 | -0.168 |
| | alpha | -3.458 | 3.985 | -0.868 | 0.395 | -0.370 |
| | beta | 6.847 | 3.625 | 1.889 | 0.072 | 0.805 |
| Frontal left | theta | -3.042 | 6.619 | -0.460 | 0.650 | -0.196 |
| | alpha | -2.458 | 5.615 | -0.438 | 0.666 | -0.187 |
| | beta | 5.889 | 4.893 | 1.204 | 0.242 | 0.513 |

# Tables

**Table 1.**

*Descriptive Statistics M(SD) for Perceptual Variables by Mode of Interaction.*

| | **MiC**<br>(n = 30) | **Mi1**<br>(n = 9) | **Mi2**<br>(n = 11) | **Mi3**<br>(n = 11) |
|---|---|---|---|---|
| **Perceived Usefulness** | 5.03 (± 1.00) | 5.42 (± 0.946) | 5.71 (± 1.28) | 4.73 (± 1.55) |
| **Confidence** | 5.50 (± 1.17) | 6.11 (± 0.782) | 6.18 (± 0.751) | 5.91 (± 1.22) |
| **Trust** | 5.33 (± 1.35) | 6.11 (± 0.601) | 6.27 (± 0.647) | 5.55 (± 1.69) |
| **Sense of Agency** | 81.2 (± 18.9) | 81.7 (± 19.1) | 76.7 (± 29.5) | 73.2 (± 24.0) |
| **NASA-TLX** | 14.4 (± 12.3) | 11.0 (± 9.30) | 4.17 (± 2.37) | 18.4 (± 15.3) |

**Table 2.**

*Global Mean EEG Connectivity (oAEC) by AI Condition and Frequency Band*

| Condition | Frequency Band | Mean | SD |
| --- | --- | --- | --- |
| Mi1 | Alpha | 0.155 | 0.043 |
| | Beta | 0.092 | 0.033 |
| | Theta | 0.159 | 0.050 |
| Mi2 | Alpha | 0.162 | 0.055 |
| | Beta | 0.090 | 0.027 |
| | Theta | 0.151 | 0.042 |
| Mi3 | Alpha | 0.124 | 0.048 |
| | Beta | 0.063 | 0.020 |
| | Theta | 0.145 | 0.071 |

**Table 3.**

*Selected significant connectivity differences between Mi2 vs. Mi1*

| Band | Region A | Region B | Mean Mi2 | Mean Mi1 | Δ Mean | $p$ |
| --- | --- | --- | --- | --- | --- | --- |
| Alpha | Frontocentral Right | Parieto Occipital | 0.172 | 0.137 | 0.035 | 0.018 |
| Alpha | Temporal Right | Occipital | 0.181 | 0.129 | 0.052 | 0.032 |
| Alpha | Frontocentral Right | Parietal Left | 0.160 | 0.131 | 0.028 | 0.034 |
| Alpha | Frontal Right | Parietal Midline | 0.123 | 0.169 | -0.047 | 0.044 |
| Beta | Central Right | Frontal Left | 0.106 | 0.075 | 0.032 | 0.002 |
| Theta | Parietal Midline | Frontocentral Left | 0.116 | 0.170 | -0.053 | 0.002 |
| Theta | Frontal Right | Parietal Midline | 0.124 | 0.197 | -0.073 | 0.003 |
| Theta | Temporal Right | Parietal Midline | 0.115 | 0.183 | -0.069 | 0.012 |

**Table 4.**

*Selected significant connectivity differences between Mi3 and Mi1.*

| Band | Region A | Region B | Mean Mi3 | Mean Mi1 | $\Delta$ Mean | $p$ |
| --- | --- | --- | --- | --- | --- | --- |
| Alpha | Parieto Occipital | Central Midline | 0.091 | 0.159 | -0.068 | 0.001 |
| Alpha | Central Right | Parieto Occipital | 0.108 | 0.167 | -0.059 | 0.001 |
| Alpha | Occipital | Frontocentral Left | 0.105 | 0.158 | -0.052 | 0.002 |
| Alpha | Temporal Left | Central Left | 0.107 | 0.171 | -0.063 | 0.002 |
| Beta | Central Right | Occipital | 0.055 | 0.094 | -0.038 | 0.001 |
| Beta | Central Right | Parietal Midline | 0.045 | 0.094 | -0.048 | 0.001 |
| Beta | Frontocentral Right | Parietal Midline | 0.049 | 0.089 | -0.040 | 0.001 |
| Theta | Central Midline | Frontocentral Left | 0.125 | 0.176 | -0.051 | 0.016 |
| Theta | Central Midline | Frontal Left | 0.135 | 0.198 | -0.063 | 0.019 |

# Figures

**Figure 1.**

*Research Model*

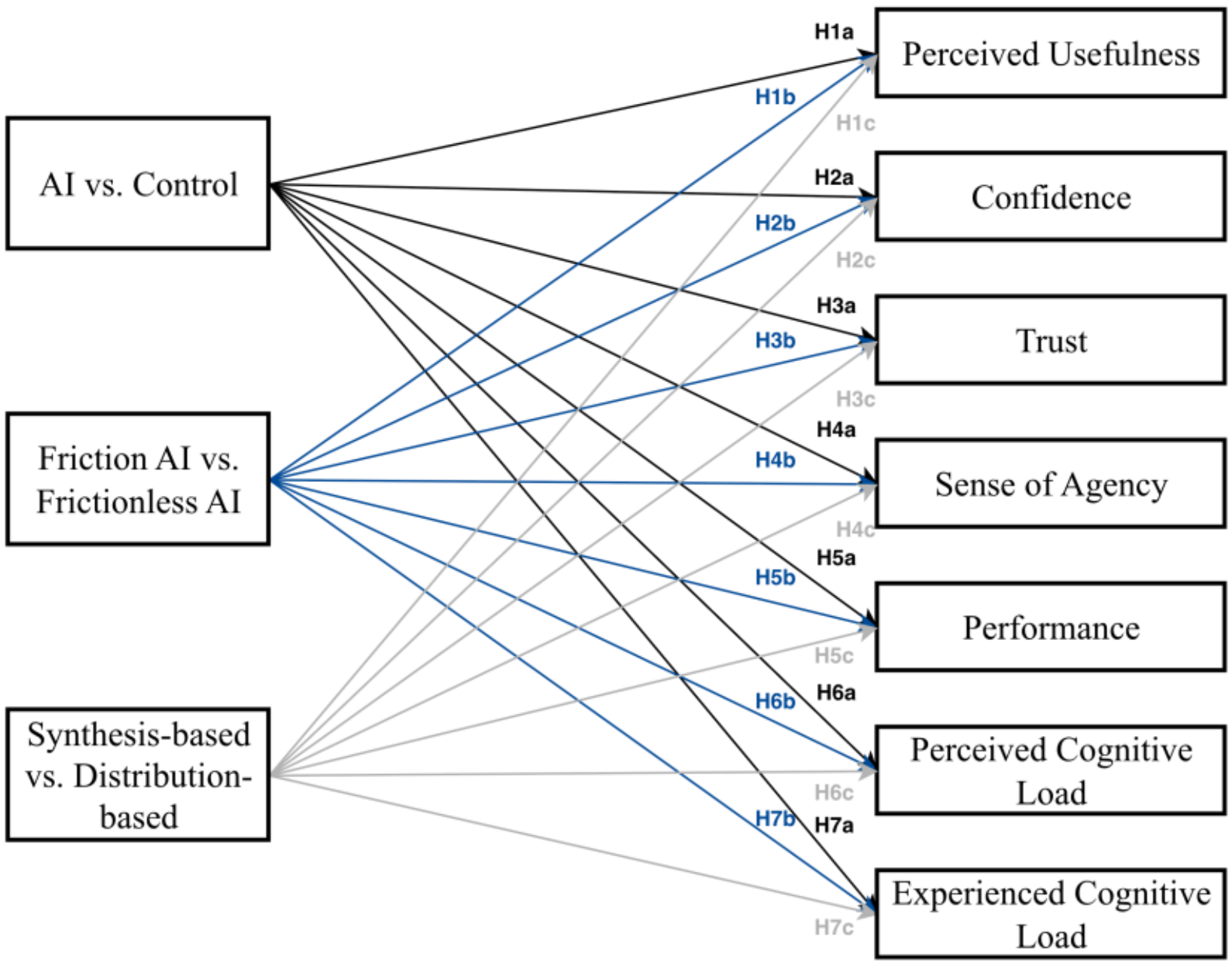

**Figure 2.**

*Stimuli by Modality*

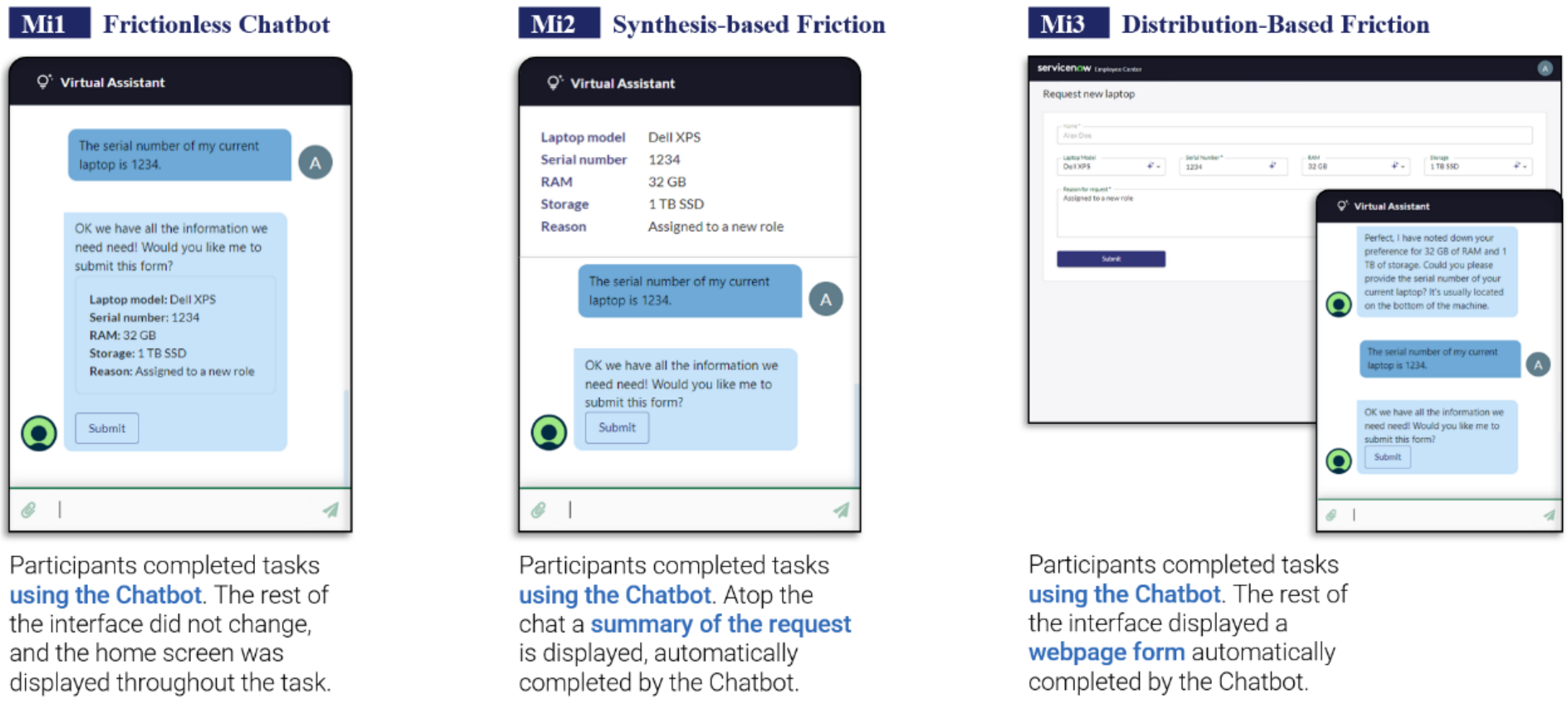

**Figure 3.**

*Spearman Rank Correlations for Dependent Variables*

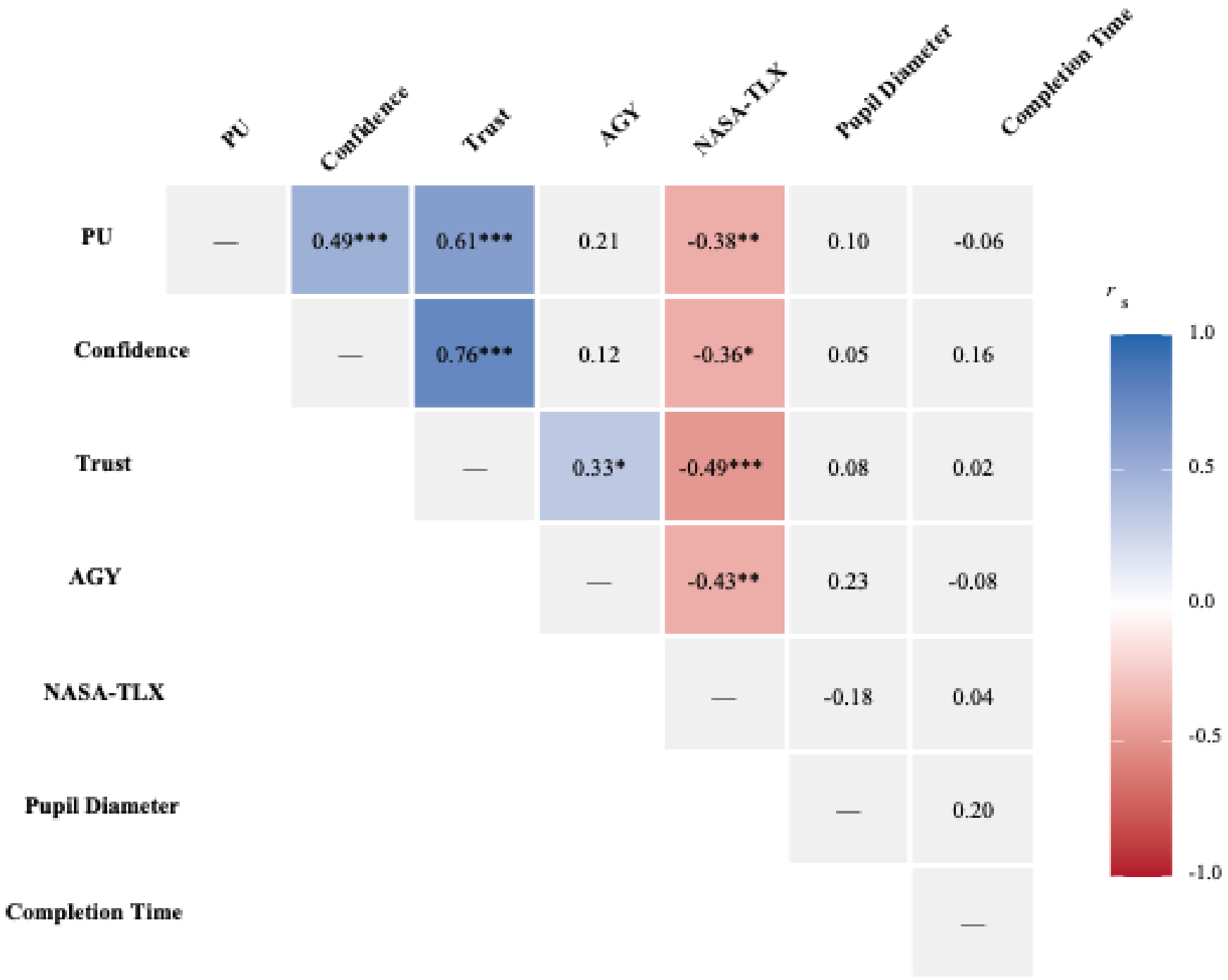

| | PU | Confidence | Trust | AGY | NASA-TLX | Pupil Diameter | Completion Time |
|---|---|---|---|---|---|---|---|
| **PU** | — | 0.49*** | 0.61*** | 0.21 | -0.38** | 0.10 | -0.06 |
| **Confidence** | | — | 0.76*** | 0.12 | -0.36* | 0.05 | 0.16 |
| **Trust** | | | — | 0.33* | -0.49*** | 0.08 | 0.02 |
| **AGY** | | | | — | -0.43** | 0.23 | -0.08 |
| **NASA-TLX** | | | | | — | -0.18 | 0.04 |
| **Pupil Diameter** | | | | | | — | 0.20 |
| **Completion Time** | | | | | | | — |

**Figure 4.**

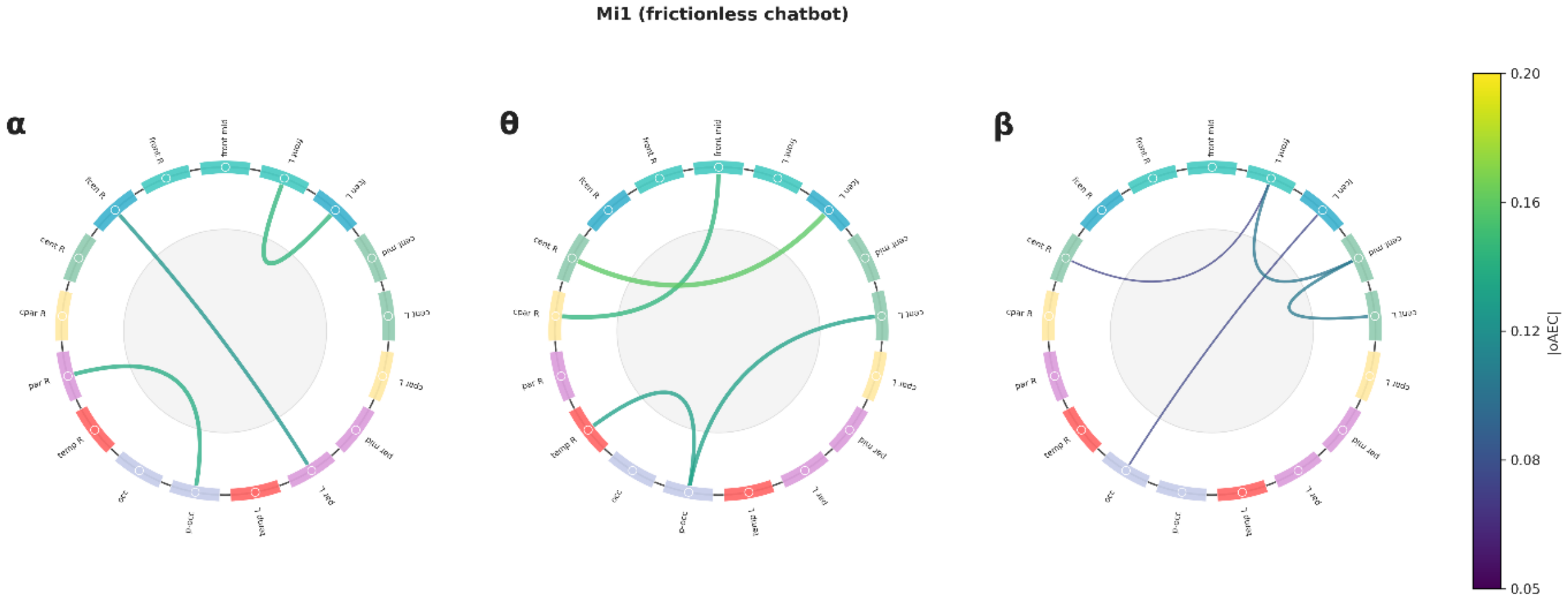

**Figure 5.**

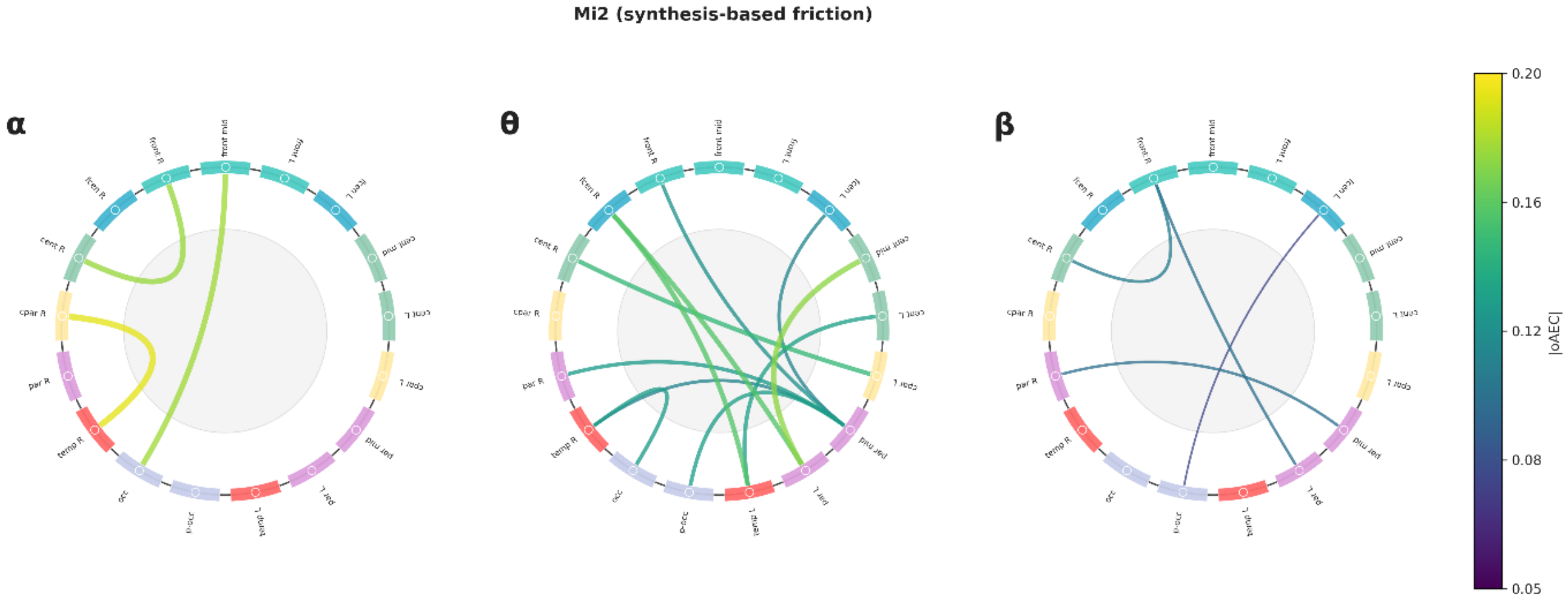

Mi2 (synthesis-based friction)
α
front mid
front L
fcen L
cent mid
cent L
cpar L
par mid
par L
temp L
p-occ
occ
temp R
par R
cpar R
cent R
fcen R
front R
θ
front mid
front L
fcen L
cent mid
cent L
cpar L
par mid
par L
temp L
p-occ
occ
temp R
par R
cpar R
cent R
fcen R
front R
β
front mid
front L
fcen L
cent mid
cent L
cpar L
par mid
par L
temp L
p-occ
occ
temp R
par R
cpar R
cent R
fcen R
front R
0.20
0.16
0.12
0.08
0.05
|oAEC|

**Figure 6.**

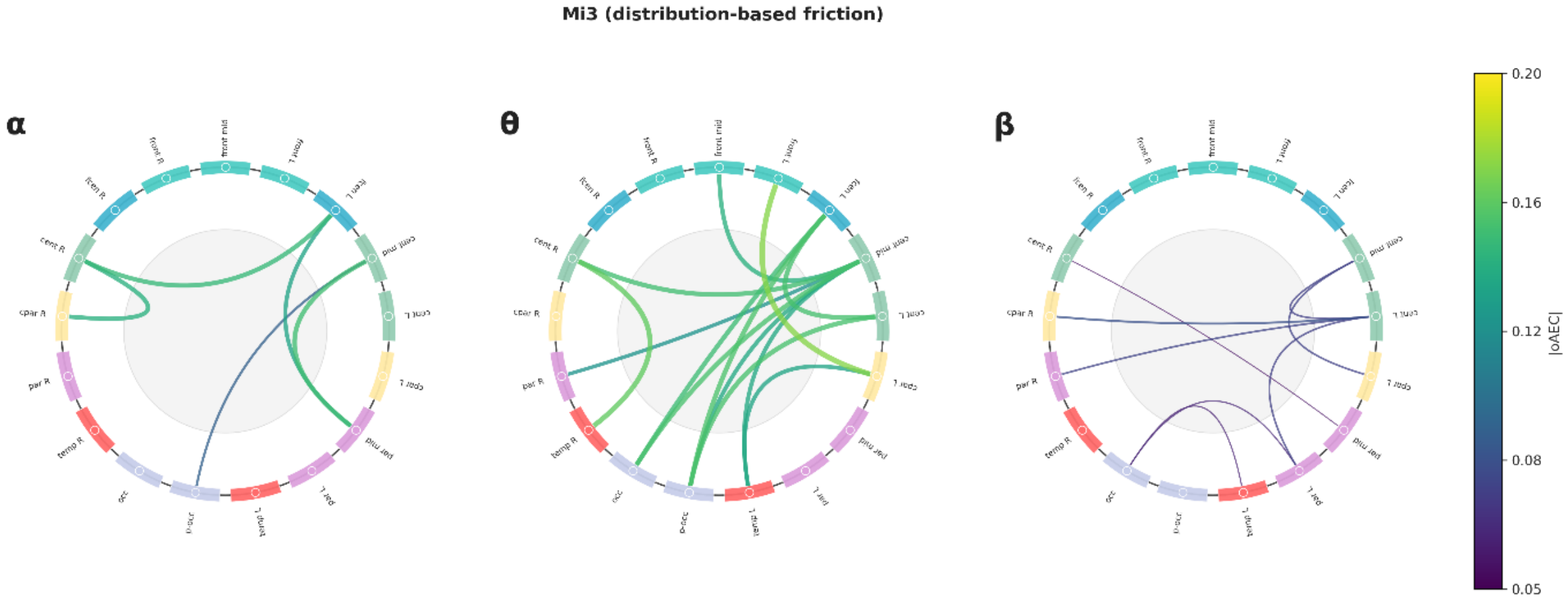

**Figure 6.**

*Validated Hypothesis Model*

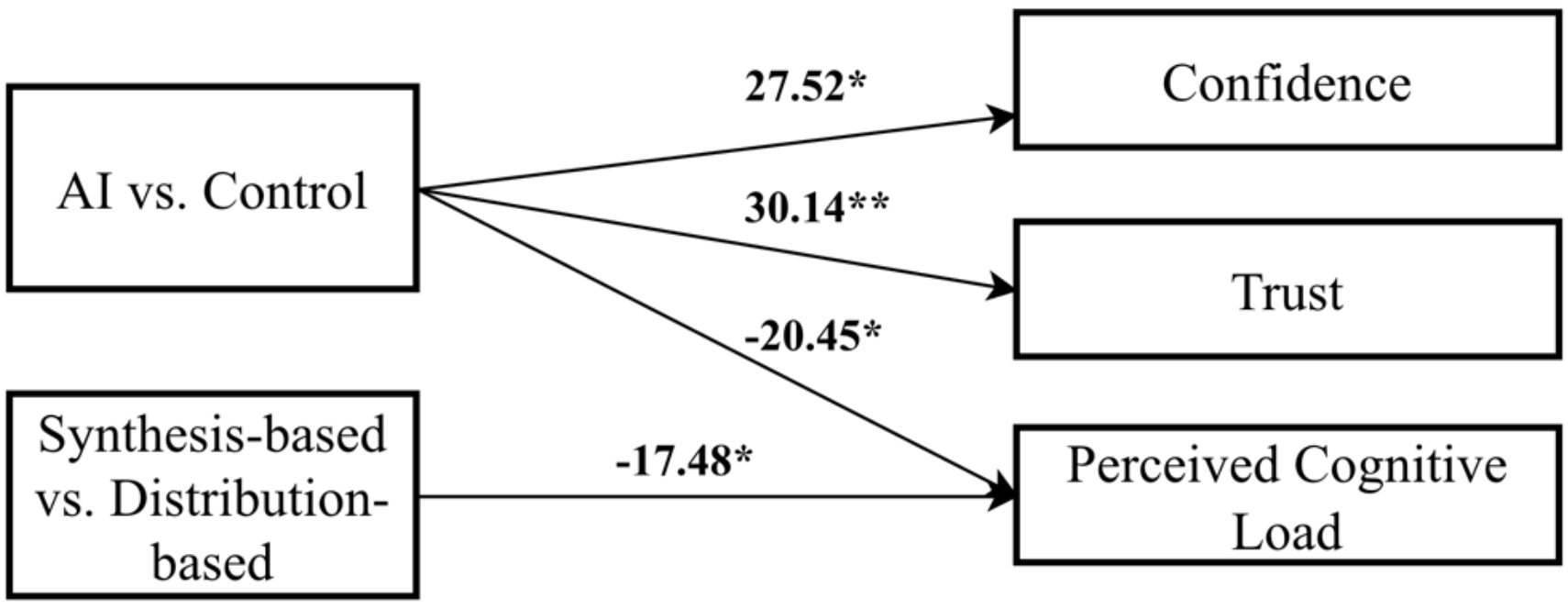

## Figure Captions

1. Research model depicting hypothesised relationships among interaction modality, perceptual outcomes, task performance, and cognitive load.

2. The three AI interaction modalities. Mi1 (frictionless chatbot), Mi2 (synthesis-based friction), and Mi3 (distribution-based friction). The control condition used the same intranet interface with the AI deactivated.

3. Upper triangle shown. Grey cells: $p > .05$. * $p < .05$ ** $p < .01$ *** $p < .001$. PU = Perceived usefulness, AGY = Sense of agency.

4. Circular network graphs illustrating significant ($p < 0.05$) functional brain connectivity (oAEC) across alpha, beta, and theta frequency bands during the frictionless chatbot condition.

5. Circular network graphs illustrating significant ($p < 0.05$) functional brain connectivity (oAEC) across alpha, beta, and theta frequency bands during the synthesis-based friction condition.

6. Note. Circular network graphs illustrating significant ($p < 0.05$) functional brain connectivity (oAEC) across alpha, beta, and theta frequency bands during the distribution-based friction condition.

7. Validated model retaining only significant hypotheses.